\documentclass[]{acmart} %
\usepackage[utf8]{inputenc}
\usepackage{textcomp}
\usepackage{newunicodechar}
\newunicodechar{−}{\textminus}
\usepackage{float}
\usepackage{tcolorbox}
\usepackage{pdflscape} %
\usepackage{longtable}  %
\usepackage{array}      %
\usepackage{makecell} 
\usepackage{fancyhdr}

\AtBeginDocument{%
  }
\definecolor{mycustomcolor}{HTML}{1F77B4}
\setcopyright{none}

\usepackage{hyperref}
\usepackage{xr-hyper}

\begin{document}

\title[Do Critical Questions Improve Argument Evaluation?]{Do Critical Questions Improve Argument Evaluation? An Experimental Study}

\author{Blanca Calvo Figueras}
\orcid{0000-0001-6939-3576}
\email{blanca.calvo@ehu.eus}
\affiliation{%
  \institution{HiTZ Center - Ixa, University of the Basque Country EHU}
  \city{Donostia}
  \state{Gipuzkoa}
  \country{Spain}
}

\author{Ramon Ruiz-Dolz}
\affiliation{%
  \institution{University of Dundee}
  \city{Dundee}
  \state{Scotland}
  \country{UK}
}

\author{Clara Seyfried}
\affiliation{%
  \institution{University of Dundee}
  \city{Dundee}
  \state{Scotland}
  \country{UK}
}

\author{Rodrigo Agerri}
\affiliation{%
  \institution{HiTZ Center - Ixa, University of the Basque Country EHU}
  \city{Donostia}
  \state{Gipuzkoa}
  \country{Spain}
}

\renewcommand{\shortauthors}{Calvo Figueras et al.}

\begin{abstract}

Artificial Intelligence (AI) systems increasingly support cognitive tasks, raising the challenge of designing systems that augment rather than replace human reasoning. We investigate this challenge by drawing on critical questions (CQs): cognitive tools from argumentation theory that support human reasoners by identifying potential weaknesses in arguments. Rather than producing judgments on users' behalf, our approach supports reflective reasoning by suggesting CQs while leaving the evaluation itself to the user. 
We report a three-phase experiment (N=201) examining whether suggesting CQs improves argument strength assessment and whether this improves participants' ability to formulate CQs independently. 
Results show that critical questioning significantly improves argument strength assessment, whether formulated by users or suggested by the system. However, participants struggled to formulate CQs on their own, with only 38.13\% of their initial questions being critical. Moreover, interacting with suggested CQs produced no clear improvement in the ability to generate CQs, with only small gains observed among participants with higher education. These findings suggest critical questioning is an effective tool for argument evaluation, but learning to formulate such questions independently remains difficult. More broadly, our findings support the design of AI systems that guide rather than replace human judgment, an approach that may help foster reasoned discussion, improve fallacy detection, and increase resilience to misinformation. 

\end{abstract}




\received{21 September 2026}

\maketitle

\section{Introduction}

The increasing use of Artificial Intelligence (AI)-based assistance systems has raised concerns about their potential to undermine users’ critical reasoning and independent judgment \cite{hadi_mogavi_chatgpt_2024, singh_protecting_2025, lee_impact_2025}. These concerns have motivated recent research exploring how AI tools might instead be designed to support critical engagement with information, rather than replace it. In particular, some approaches propose using these assistants to prompt users with \textit{critical questions}, which encourage reflection, scrutiny of assumptions, and evaluation of evidence \cite{calvo-figueras-agerri-2024-critical}.

Critical questions (CQs) are a well-established concept in argumentation theory and critical reasoning research \cite{walton_argumentation_2008}. They are questions that target the underlying assumptions, inferential links, and contextual dependencies of an argument, and are designed to identify their potential weaknesses. Unlike general or background questions, CQs are used to detect inferential vulnerabilities under which the argument would be weakened or defeated. These questions are linked to the notion of \textit{argumentation schemes} developed by \citet{walton_argumentation_2008}. Argumentation schemes %
are common patterns of reasoning that people use to support a conclusion. These are not strict rules of logic, like mathematical proofs. Instead, they represent plausible forms of defeasible reasoning, which can be overturned by new evidence. Critical questions indicate the paths to the blind spots these schemes might contain. 
For example, for an argument constructed using the argumentation scheme \textit{argument from cause to effect}%
, its CQs may concern the likelihood of the cause occurring or the existence of mitigating factors, whereas in an \textit{argument from expert opinion} they may concern the expert’s credibility or domain relevance. By identifying which questions are genuinely critical to an argument’s strength, reasoners can more effectively evaluate whether additional information could meaningfully change their assessment. The present work operationalises CQs as questions whose answers have the potential to alter the justified strength of an argument. Previous experiments have shown the potential of these questions for developing immunity towards disinformation \cite{musi_developing_2023}. However, more empirical evidence is needed to understand the effect that prompting users with these questions might have in their critical thinking skills.

The present study investigates the impact that suggesting CQs can have on users’ ability to assess argument quality. Specifically, we examine whether exposure to suggested CQs improves participants’ capacity to identify relevant contextual information and to make more accurate judgments about argument strength. 

We conduct a three-phase experiment (pre-intervention, intervention, post-intervention) comparing a control group with an experimental group. Across all phases, participants complete a three-step task: rating an argument's strength with minimal context (step 1), asking questions to uncover the weak spots of the argument (step 2), and re-rating the argument while noting which answers influenced their update (step 3). During the intervention phase, the experimental group is provided with suggested CQs in step 2, each of which highlights the weak spots of the argument. We examine whether the exposure to these suggested CQs improves participants' ability to identify relevant context and make more accurate and convergent evaluations. %
The design of the study also allows us to investigate how well the participants formulate critical questions, whether they improve their questioning after having been exposed to critical questions in the intervention phase, and how do the obtained answers influence their second rating, allowing us to identify their reasoning paths. %

The results show that prompting participants with suggested CQs does increase their ability to better assess the strength of arguments (more accurately and with greater convergence). %
Similarly, participants give better ratings when they are able to write more questions with critical value themselves. However, in general, participants do not write many critical questions: of all the questions they ask in the initial phase (pre-intervention), only 38.13\% are critical. Learning to write CQs independently is also shown to be a difficult task: after the experimental group has been through the intervention (i.e., they have been suggested CQs for 6 consecutive arguments), the percentage of critical questions participants ask is very similar to the pre-intervention phase. However, we observe an interesting pattern in our data, revealing that the level of education plays an important role in the learning process of asking CQs. We further find that the specific pieces of information participants seek out differ depending on whether they are selecting from suggested CQs or generating their own questions. 

Closely analysing participants' questions, we observe that they tend to ask questions that can help them choose the best course of action in the given context. However, these questions are not always useful to challenge the actual content of the argument, as they instead focus on finding new arguments for the given situation. We also observe that the structure of some argumentation schemes is easier to spot than others, and that some participants are not able to identify that recognising a piece of missing information is itself information. %

This paper makes the following contributions. As an empirical contribution, we provide evidence that critical questions help participants assess arguments more accurately; that people have difficulty formulating good critical questions on their own; and that mere exposure to critical questions may not be sufficient to improve people's own ability to ask them. As a dataset contribution, we gather and share data on how people choose to question arguments, offering a resource for studying human reasoning processes when confronted with an argument. As a methodological contribution, we design and release an experiment for testing people's ability to recognize the weak spots of an argument, together with the accompanying data, providing a reusable paradigm for future work on argument evaluation and Critical Questions Generation.\footnote{The data is available in this repository: \url{https://anonymous.4open.science/r/Contextual-Argument-Strength-and-Critical-Questions-E7AE/README.md}}

\section{Theoretical Framework}
\label{sec:theory}

Critical questions are an essential element of the notion of \textit{argumentation schemes}. Argumentation schemes define the underlying inferential structure of arguments %
\cite{walton_argumentation_2008}. These schemes are defeasible by definition, meaning that their conclusions can be accepted only provisionally while there is no evidence that refutes them. Defeasible arguments are the most common arguments in everyday discussions, and knowing what to ask before accepting them is an important skill. %

In pedagogical terms, argumentation schemes can be used ``as a way of providing students with additional structure and analytic tools with which to analyse natural arguments and evaluate them critically'' \cite{walton_argumentation_2008}. In this approach, critical questions function as memory heuristics: a way to recall the missing information in the argument.

While CQs have been long thought of as a closed set of questions related to each argumentation scheme, recent work has shown that restricting CQs to certain sets might be problematic \cite{hernandez_disentangling_2023, calvo-figueras-agerri-2024-critical}. Nonetheless, when decoupling CQs from the boundaries of argumentation schemes, it becomes important to confine them to a concrete definition. 

Most definitions of CQs are highly linked to their function. Following this tradition, it could be argued that a good critical question is the one that fulfils its goal: pointing at potential reasons to \textit{rebut the argument}. Moreover, CQs can not only attack the acceptability of an argument by defeating its conclusion, but also undercut it by attacking the connection between the premises and the given conclusion \cite{pollock_defeasible_1987}. \citet{calvo-figueras-agerri-2024-critical} operationalised the identification of CQs by asking if the answer to the given question could potentially diminish the acceptability of the argument. An illustrative example of this boundary can be found in this work:

\begin{enumerate}
    \item \textbf{Argument}: \textit{If people pour into the USA, then Americans lose their jobs.}
    \item \textbf{Critical question}: \textit{Is there evidence that immigrants are the cause of Americans losing jobs?}
    \item \textbf{Critical question}: \textit{Are there other factors that might explain Americans losing jobs?}
    \item \textbf{Background question}: \textit{What types of jobs do immigrants commonly work in when they move to the USA?}
\end{enumerate}

For an argument such as (1), both questions (2) and (3) have critical value, as certain answers such as "\textit{There is no evidence that links the two events.}" or "\textit{The main factor observed by analysts for job losses is automation.}" would both diminish the strength of the argument. Instead, knowing the types of jobs migrants commonly do (4), could be interesting background information, but its answer alone could not diminish the strength of the given argument.

\section{Related Work}
\label{sec:related}

In recent years, the concern for AI-based assistance systems affecting people's critical thinking skills has been growing, with education professionals fearing that these technologies might promote "superficial learning habits and erode students' social and critical thinking skills" \cite{hadi_mogavi_chatgpt_2024}. Recent empirical work has shown that users show different levels of reliance on AI when assessing disinformation, depending on their decision-making patterns \cite{mei_passing_2026}. Worryingly, another study has shown that an opinionated writing assistant could influence people's opinions, raising alarms about the potential underpinning consequences these systems could have on the long term \cite{jakesch_co-writing_2023}. Current literature on people's evaluation of AI-generated suggestions is looking into how to evaluate this reliance \cite{raees_people_2026}, as well as how to prevent it \cite{bucinca_trust_2021}. While the present study does not address over-reliance directly, it does propose using Large Language Models (LLMs) to enhance critical thinking by guiding users to consider all aspects of an argument, rather than simply outputting a complete assessment.

Critical thinking (CT) has long been recognized as one of the most important thinking skills, yet research on how to test and teach it remains limited \citep{alsaleh2020teaching}. 
The Watson-Glaser test is probably the best-known CT test \cite{watson1980watson}. It is an aptitude test designed to evaluate judgment and decision-making, and is widely used in business contexts such as hiring. However, its design has drawn criticism. For instance, \citet{possin_critique_2014} pointed out that the test asks "\textit{Is the conclusion true given the context?}" when it actually means "\textit{Is the conclusion valid given the context?}", a distinction that could mislead anyone with formal training in logic, since truth and validity are different concepts. Beyond this wording issue, the test's question format arguably discourages critical thinking itself: participants must judge "truthfulness" based on a narrow slice of context, with no room to question that context, and must accept all given premises as true simply to score well. %

Educators in various disciplines have attempted to incorporate aspects of CT into their teaching \citep{snyder2008teaching}. Generally, CT interventions have used strategies such as engaging in debate, questioning techniques, group discussions, linguistic and argument analysis, phenomenology, writing activities, and problem-based learning \citep{alsaleh2020teaching, larsson2017understanding}.  
Some evidence exists that argumentation-based approaches might support the development of CT skills \cite{sanders1994does, giri2020effect, meral2021effects} through tasks such as evaluating argument validity or practising how to find compromise between multiple positions \cite{blair2021studies}. However, despite efforts to make concrete suggestions for applying those principles with respect to good pedagogical practices, there is generally acknowledged to be a gap in terms of teaching CT skills, and particularly incorporating the use of new technologies \citep{alsaleh2020teaching}.

Recently, increasing amounts of research have looked at the potential of AI technologies to support critical skills. These include: reducing conspiracy beliefs durably through chatbot interaction \cite{doi:10.1126/science.adq1814}, fostering people's understanding of other's points of view through narrative synthesis \cite{overney_human-ai_2026}, or teaching children how to identify biases with image generation \cite{dangol_reading_2025}. These empirical studies show the potential of using new technologies to enhance CT capacities. Moreover, the growing interest in this research direction is further illustrated by the recent organization of workshops in developing tools that can enhance cognitive tasks \cite{tankelevitch2025understandingprotectingaugmentinghuman, zhang_tools_2026}.

Since the use of questions to foster critical thinking dates back to Socratic times, recent approaches have looked at using AI to generate these questions \cite{favero_enhancing_2025}. 
However, little quantitative empirical research has examined the effectiveness of automated questioning interventions. One exception is \citet{10.1145/3544548.3580672}, who presented participants with claim–evidence statements and asked them to assess the logical validity of the underlying reasoning. Participants who used a questioning system performed significantly better than those who instead received explanations. We share the authors' goal of promoting a "human–AI interaction that encourages users to evaluate information independently rather than accepting AI feedback at face value", but our approach differs in three main ways. First, their study focuses on formal logical validity (whether a conclusion follows from its premises), whereas we address defeasible reasoning, where arguments are only provisionally valid (see Section \ref{sec:theory}), more closely mirroring everyday reasoning. Second, we use fictional and everyday scenarios with little or no controversial content to reduce the influence of prior beliefs and better approximate daily reasoning. Finally, their intervention relied on a single generic question ("Does the \{conclusion\} follow the \{premise\}?"), whereas our approach employs structured feedback, with CQs guiding participants toward specific potential weaknesses in an argument.

Argumentation theory in general, and argumentation schemes and CQs in particular, have been designed to promote critical thinking, but not much quantitative empirical work exists on testing its impact. Exceptions include \citet{musi_developing_2023}, where they developed a chatbot that outputted CQs from a database of possible issues to promote user's immunity versus disinformation; and \citet{song_applying_2014}, who found that human annotations identifying the CQs present in essay evaluations contributed significantly to automatically predicting the grade of the essay. Whereas these studies investigated using CQs for detecting misinformation and essay evaluation, to the extent of our knowledge, no empirical work has tried to assess their impact in the more explicit task of evaluating individual arguments.

In line with these efforts, \citet{calvo-figueras-agerri-2024-critical} proposed automatically generating CQs using LLMs, with the goal of enhancing CT. While they showed that current off-the-shelf LLMs struggle generating this type of questions, \citet{kanadan2025can} reached a new state-of-the-art by suggesting that models specifically fine-tuned for the task can achieve a satisfactory performance. 
To the best of our knowledge, no previous work has empirically investigated the potential effects of this technology on critical thinking. Therefore, examining how users respond when prompted with suggested critical CQs is an important step toward understanding how AI can be used constructively to support and foster CT.

In sum, although the use of AI to encourage critical thinking is gaining increasing attention, there remains a lack of empirical research on both how to assess CT and how to effectively teach it. The methodological contribution of this work addresses this gap. Additionally, prompting users with CQs has been proposed as a potential approach for enhancing CT, but the effectiveness of such an approach has yet to be empirically established. This work addresses this research gap from two complementary perspectives. First, we investigate how users respond to suggested CQs and whether such prompts can improve their argument assessment. Second, we examine participants’ ability to formulate CQs themselves and assess whether exposure to suggested CQs can help them develop this skill. In doing so, we explore not only whether AI can prompt critical thinking, but also whether it can contribute to teaching users how to think critically.

\section{Methods}
\label{sec:methods}

In what follows, we present our study design, describe the creation of the data needed for the experiment, the technical implementation, the metrics used, and the hypotheses to be tested.

\subsection{Study Design}
\label{sec:design}

\begin{figure}[h]
  \centering
  \includegraphics[width=\linewidth]{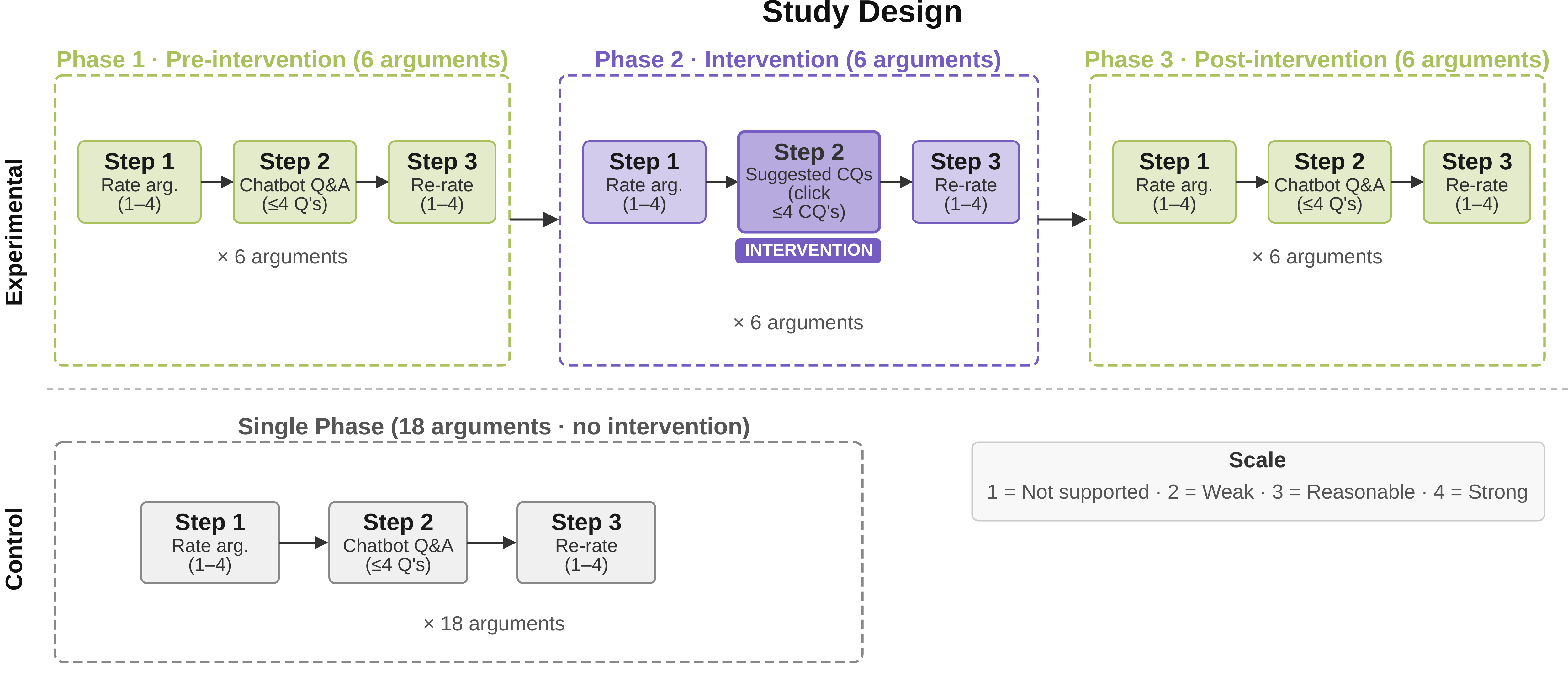}
  \Description{Diagram of the study design. }
  \caption{Study Design: The experiment consists of repeating a three-step task ($rate \longrightarrow ask \longrightarrow rate$) for 18 arguments. In the experimental phase, the 6 middle arguments conform the intervention phase, in which the questions are suggested instead of written independently. In the rating steps, the participants can rate from 1 to 4, 1 meaning "Not supported" and 4 "Strong".}
  \label{fig:design}
\end{figure}

In this study we employed a mixed within-between subjects design to examine the ability of participants to evaluate arguments using CQs in both an experimental and a control group. The study design is illustrated in Figure \ref{fig:design}.

The experimental group had three phases: pre-intervention, intervention, and post-intervention phase. In each of these phases the participants had to evaluate 6 different arguments. For each argument, they first encountered a step where they had to read the situation (A short sentence such as "\textit{Alex, your neighbour, is wondering if they should glue the torn shower door strip or replace it. Casey, a friend, argues:}"), and the argument (e.g. "\textit{I tried glue on a similar strip before; it held for a month and then failed."}). 

In this first step, the task was to rate the argument's strength using a slider that went from 1 to 4, where 1 represented an argument that was not supported, and 4 a strong argument, with half points also being possible (e.g. 2.5). In the second step, the participants were able to ask up to 4 questions about the context of the argument to a chatbot interface. The answers gave them information about the actual context in which the argument was being used, providing the participants with further reasons to assess the strength of the argument. Finally, in a third step, they had to rate the argument again. Right under the slider, the participants had a checkbox with the answers they had obtained in the questioning step, where they were asked to indicate which answers had influenced their rating. %

The intervention phase of the experimental group (Phase 2) differed from the other two phases because, in step 2, instead of a chat interface where participants could freely write questions, they had a set of questions suggested to them. These questions were all critical. The participants were able to get the answers of 4 of these CQs by clicking on them. In the third step, they were asked to rate the argument again, and to indicate which answers had influenced them. 

Participants in the control group had no intervention phase. While their arguments were also divided into 3 groups of 6 for comparison purposes, all their phases looked the same, with the chatbot interface being displayed for each of the 18 arguments. 

It is important to note that the explicit term \textit{critical questions} was never used in the  participants' instructions, nor were they introduced to the concept of CQs as the theory defines it. Instead, they were required to "\textit{ask questions which allow [them] to challenge the argument's strength}". This instruction should have led them to ask CQs. However, since the participants had not been trained, not all their questions had critical value. This decision was intentional, as it allowed to both observe the initial capacity of the user to ask questions with critical value, as well as the impact of the suggested questions and the learning effect of the intervention. %
The instructions the participants received, the interface, and the questions they were asked before and after the experiment can be found in Appendix \ref{app:study}. 

To test the participants, we had 5 different sets of 6 arguments each, which appeared randomly for different participants in different phases. 
The creation of these materials is described in the upcoming section.

This study was approved by the %
Research Ethics Committee [ANONYMISED], and was pre-registered in OSF.\footnote{\url{https://osf.io/7kavh/overview?view_only=c3dcab03ce5c4763bdff15a6f097bd67}}

\subsection{Data Creation Pipeline}
\label{sec:study_materials}

For this study we needed to have: (1) situations to debate about, (2) arguments about these situations, (3) reference CQs, (4) an extended context in which the debate takes place, and (5) a gold rating of the strength of the arguments in that particular context. In order to develop these research materials, we had four requirements:

\begin{enumerate}

\item \textbf{Non-controversiality}: Since participants might hold strong prior beliefs regarding controversial topics, which could substantially influence their evaluations \cite{deans-browne_for_2026}, the arguments were selected to concern topics that were as non-controversial as possible. While controversy and prior beliefs can play an important role in argument assessment, the study aimed to minimise the influence of the \textit{controversy} variable as much as possible.

\item \textbf{Contextuality}: The arguments were required to exhibit context-dependent strength. That is, an argument could be flawed in situations where its premises do not hold, but strong when those premises hold. Accordingly, the arguments were selected such that their strength could vary depending on the answers retrieved about the relevant context.

\item \textbf{Simplicity}: The situations and arguments were designed to be simple and readily understandable to participants with diverse backgrounds. This was intended to minimise the need for participants to seek external information or spend excessive time interpreting the arguments. 

\item \textbf{Schematic Diversity}: Finally, the arguments were constructed according to a range of different argumentation schemes, requiring participants to consider different types of questions when evaluating them.

\end{enumerate}

While public datasets containing debates and arguments are common, these are generally about controversial topics, and very rarely include arguments that are context dependent. For instance, Kialo debates, subreddit ChangeMyView datasets, or the reddit-logic dataset \cite{egawa-etal-2020-corpus, bezou-vrakatseli-etal-2025-large} do include structured and real debates. However, their questions are generally controversial and almost always non-context dependent. For reference, these are some of the highly-controversial topics in these datasets: 
\begin{itemize}
    \item \textit{Are open borders a good idea?} (from Kialo debates)
    \item \textit{Marriage and relationships are socially constructed. Monogamy is a cultural norm, not a natural preference.} (from reddit-logic)
    \item \textit{Trump is irrevocably damaging America's alliances and standing.} (from ChangeMyView)
\end{itemize}

While there are other less-controversial topics, the arguments included in these datasets are almost always non-dependent on a context, as they are either supporting or against the issue in all situations. For example:
\begin{itemize}
    \item \textit{Are professional players paid too much?} (from Kialo)
    \item Argument against: \textit{No one person is worth millions of dollars a year.}
    \item Argument supporting: \textit{Professional athletes deserve this money because they have short risky careers.}
\end{itemize}

\begin{figure}[h]
  \includegraphics[width=0.9\linewidth]{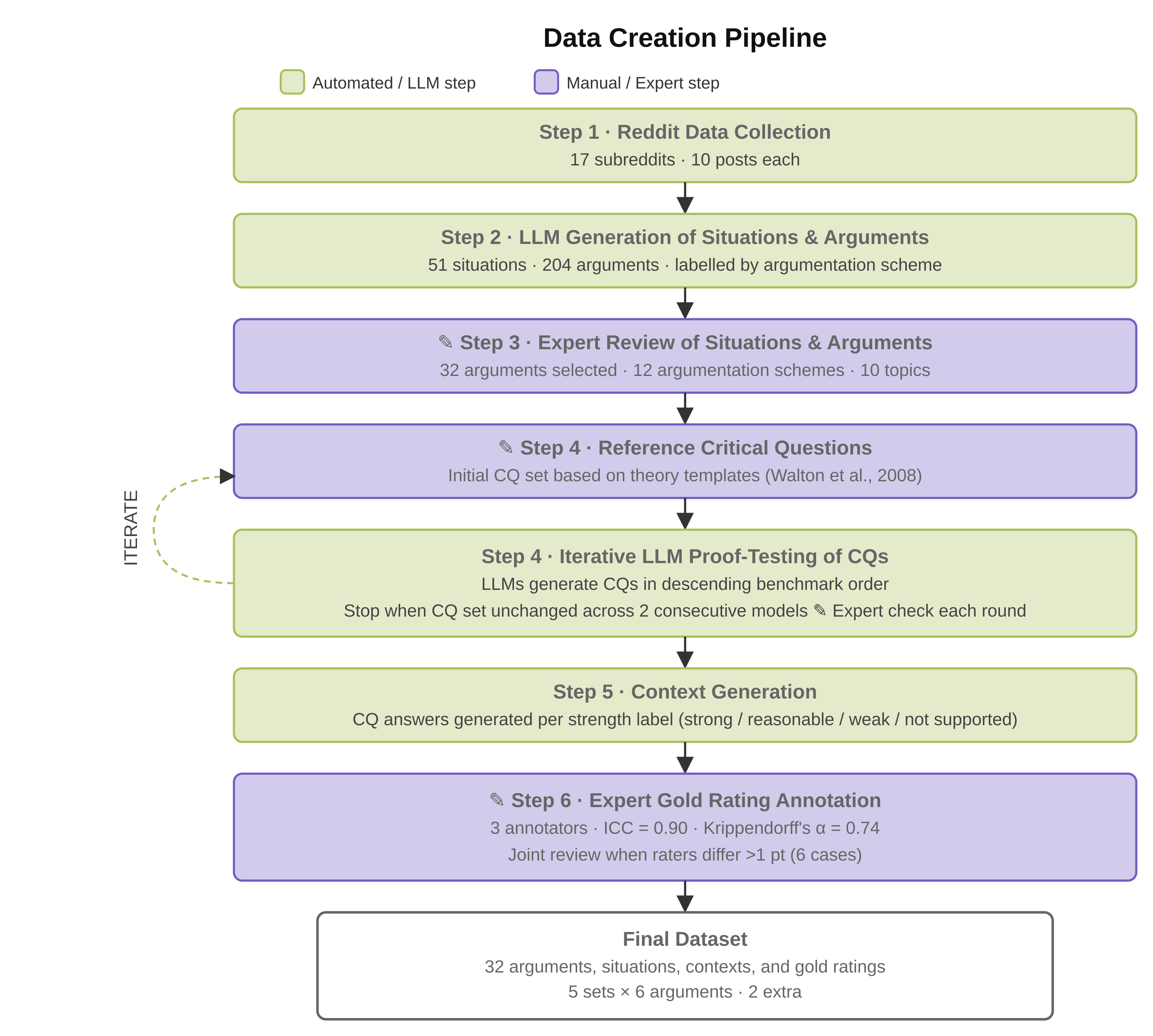}
  \Description{Data creation pipeline.}
  \caption{Pipeline for the creation of the study materials. The green steps are automated steps and the purple steps are performed manually.}
  \label{fig:pipeline}
\end{figure}

Since we could not find an existing dataset that satisfied all of our requirements we created our own. To achieve this, we collected posts from relevant subreddits describing practical decisions, then processed the data through a pipeline combining prompting and manual curation to meet our criteria for simplicity and diversity. In the following, we describe the pipeline, which can also be found in Figure \ref{fig:pipeline}.

\subsubsection{Data Collection}

In Reddit, we looked for subreddits that were likely to contain practical advice, as these are usually more context dependent. We selected 17 subreddits: \textit{laptops, homeimprovement, personalfinance, frugal, buyitforlife, careeradvice, jobs, entrepreneur, homelab, diy, smallbusiness, nutrition, eatcheapandhealthy, running, languagelearning, gradschool}, and \textit{ultralight}. Then, we extracted 10 posts that seemed to be considering practical decisions from each subreddit (see the regular expression used in Appendix \ref{app:regex_dec}), and looked for the comments of these posts that seemed to be providing practical advice (see the regex in Appendix \ref{app:regex_adv}). 

\subsubsection{Generation of Situations and Arguments}

For each subreddit, we took the 10 posts and associated comments and prompted an LLM to observe the topics people were interested in, the way the comments argued for the best solution, and to create 3 new simplified situations, with arguments about these situations, constructed using a variety of argumentation schemes (see technical details in Appendix \ref{app:situation_prompt}). 

\subsubsection{Review of Situations and Arguments}

The previous process generated 51 situations and 204 arguments related to these situations, with an unequal distribution of argumentation schemes. We manually checked each of the arguments to ensure they were related to the situation and matched the assigned argumentation scheme. Some argumentation schemes were never used by the LLM, while others were always used wrongly or mistaken for other schemes. After filtering, the resulting 88 arguments were distributed as shown in Table \ref{tab:arg_distribution}.

From the correct arguments, we chose 1 argument per situation, with the aim of having a set of arguments as diverse as possible. This resulted in 32 arguments, related to 32 situations, built from 12 different argumentation schemes, and spanning 10 topics. Some manual editing was performed on these questions: mainly, giving names to the characters involved in the situations. To the extent possible, we used gender-neutral names to reduce potential gender biases from participants.

\subsubsection{Reference Critical Questions}
\label{sec:ref_cqs}

In order to write a complete set of reference critical questions we resorted to CQs coming from the argumentation schemes theory by \citet{walton_argumentation_2008}, and expanded and proof-tested the completeness of this set of questions using LLMs \cite{calvo-figueras-agerri-2024-critical}. We ensured the reference questions were general enough to account for any phrasing participants might use, while making sure we addressed any potential inferential vulnerability. We defined an inferential vulnerability as a structurally distinct way in which an argument’s inference from evidence to conclusion could fail. 

The generation procedure we followed was: 
\begin{enumerate}
    \item An expert in argumentation schemes reads each argument and writes questions keeping the theoretical CQs from the argumentation schemes as a reference. We use these questions as the base set. 
    \item Then, we ask state-of-the-art LLMs to generate CQs for the argument.
    \item After each generation, an expert checks if all the newly generated questions are already covered by the base set, by ensuring no new inferential vulnerabilities are contained in this newly generated questions. If new inferential vulnerabilities are found, the set is modified either by making the existing reference CQs more general, or by adding questions addressing the new inferential vulnerabilities. 
    \item We adopt a recursive strategy in which models are asked to generate new CQs in descending order, starting with the best performing models in the CQs-Gen benchmark \cite{calvo-figueras-agerri-2025-benchmarking}. The task is repeated sequentially with each subsequent model in the ranking until no further modifications in the CQs reference set are needed. That is, when the set of questions of an argument has not changed in the last 2 proof-checks we consider that set complete. The technical information on the LLMs and the prompt used can be found in Appendix \ref{app:cq_generation}. 
    \item The completeness of the sets is further assessed during the pilot study, where the evaluation method is tested (see Sections \ref{sec:quality_questions} and \ref{sec:pilot}). 
\end{enumerate}

These questions will serve as both the references questions to compare the participant's questions to, and the suggested CQs that the participants will encounter in the intervention. 

\subsubsection{Context Generation}

To ensure a balanced distribution of argument's strength in our dataset, we began the context generation by assigning a random strength label to each argument, so that 25\% of the arguments would fall into each strength value: (1) not supported, (2) weak, (3) reasonable, and (4) strong. Then, we generated a context that would make the argument fall into that strength value. 

To avoid the model generating a completely against or completely in favour context, it was generated in a structured way: first, each critical question was answered one by one, and later, a paragraph with additional neutral context was generated. For each strength label, the distribution of the critical questions was manually engineered:
\begin{itemize}
    \item \textit{Strong arguments}: Under this label, 2 to 3 CQs should be answered with irrefutable information (relative to the total amount of questions), while the rest of the answers should be neutral.
    \item \textit{Reasonable}: 70\% of the answers to the CQs should support the argument, while the remaining 30\% should be neutral.  
    \item \textit{Weak}: 30\% of the answers should support the argument, and 70\% should undermine it. 
    \item \textit{Not Supported}: 2 to 3 answers should invalidate the argument (relative to the total amount of questions), with the remainder being neutral.
\end{itemize}

Each answer was generated independently, but we kept track of the previously generated responses to ensure coherence. Finally, the neutral background paragraph was generated to provide information the participants might ask about, even if not critical. The complete technical information can be found in Appendix \ref{app:context_generation}. 

\begin{table}[h]
\small

  \begin{tabular}{lc}
    \toprule
    \textbf{Statistic} & \textbf{Value} \\
    \midrule
    Num. source subreddits & 17 \\
    Num. Reddit posts sampled & 170 \\
    NUm. situations generated & 51 \\
    Num. arguments generated & 204 \\
    Num. arguments retained (after filtering) & 88 \\
    Num. final situations / arguments used & \bf 32 \\
    Num. argumentation schemes represented & 12 \\
    \midrule
    Avg. reference CQs per argument (SD) & 6.1 (2.16) \\
    Min / max reference CQs per argument & 4 / 12 \\
    \midrule
    Num. arguments per strength label (not supported / weak / reasonable / strong) & 8 / 8 / 8 / 8 \\
    Avg. expert gold rating (SD) & 2.36 (0.99) \\
    Inter-annotator agreement (ICC) & 0.90 \\
    Inter-annotator agreement (Krippendorff's $\alpha$) & 0.74 \\
    \midrule
    Avg. context length, in words (SD) & 398.17 (63.19) \\
    Avg. argument length, in words (SD) & 14.1 (2.80) \\
    \midrule
    \bf Num. Args. per scheme (in final 32) &  \\

Practical Reasoning & 6 \\

Argument from Consequences & 5 \\

Argument from Analogy & 5 \\

Argument from Popular Practice & 4 \\

Argument from Values & 3 \\

Argument from Expert Opinion & 2 \\

Argument from Danger Appeal & 2 \\

Argument from Example & 1 \\

Argument from Position to Know & 1 \\

Argument from Alternatives & 1 \\

Argument from Bias & 1 \\

Argument from Cause to Effect & 1 \\

\midrule
    \bf Num. Args. per topic &  \\

House & 6 \\

Technology & 5 \\

Job & 4 \\

Sport & 3 \\

Food & 3 \\

Business & 3 \\

Education & 3 \\

Life-style & 2 \\

Finance & 2 \\

Clothes & 1 \\
\bottomrule
  \end{tabular}
   \caption{General statistics of the study materials.}
    \label{tab:stats}
\end{table}

\subsubsection{Expert Gold Rating}

While we generated the contexts to fit a specific strength value (not supported, weak, reasonable, or strong), the automated context generation might not have performed exactly as we expected. Therefore, to obtain the gold rating of the arguments in the resulting context, three expert annotators (among authors of this work) rated the strength of each argument by reading the entire context. The gold rating was defined using the average of these ratings. The inter-annotator agreement calculated with Interclass correlation coefficient was 0.90, and using Kippendorf’s Alpha it was 0.74. If the rating difference between two experts was over 1 point, the argument was reviewed between the 3 annotators to resolve potential ambiguities of the context. After the independent annotation, 6 arguments had to be reviewed together. During manual review, information in the context was made clearer, and some neutral information was added, such as the price of items being compared, a fact participants might often ask.%

\begin{figure}
    \centering
    \includegraphics[width=0.85\linewidth]{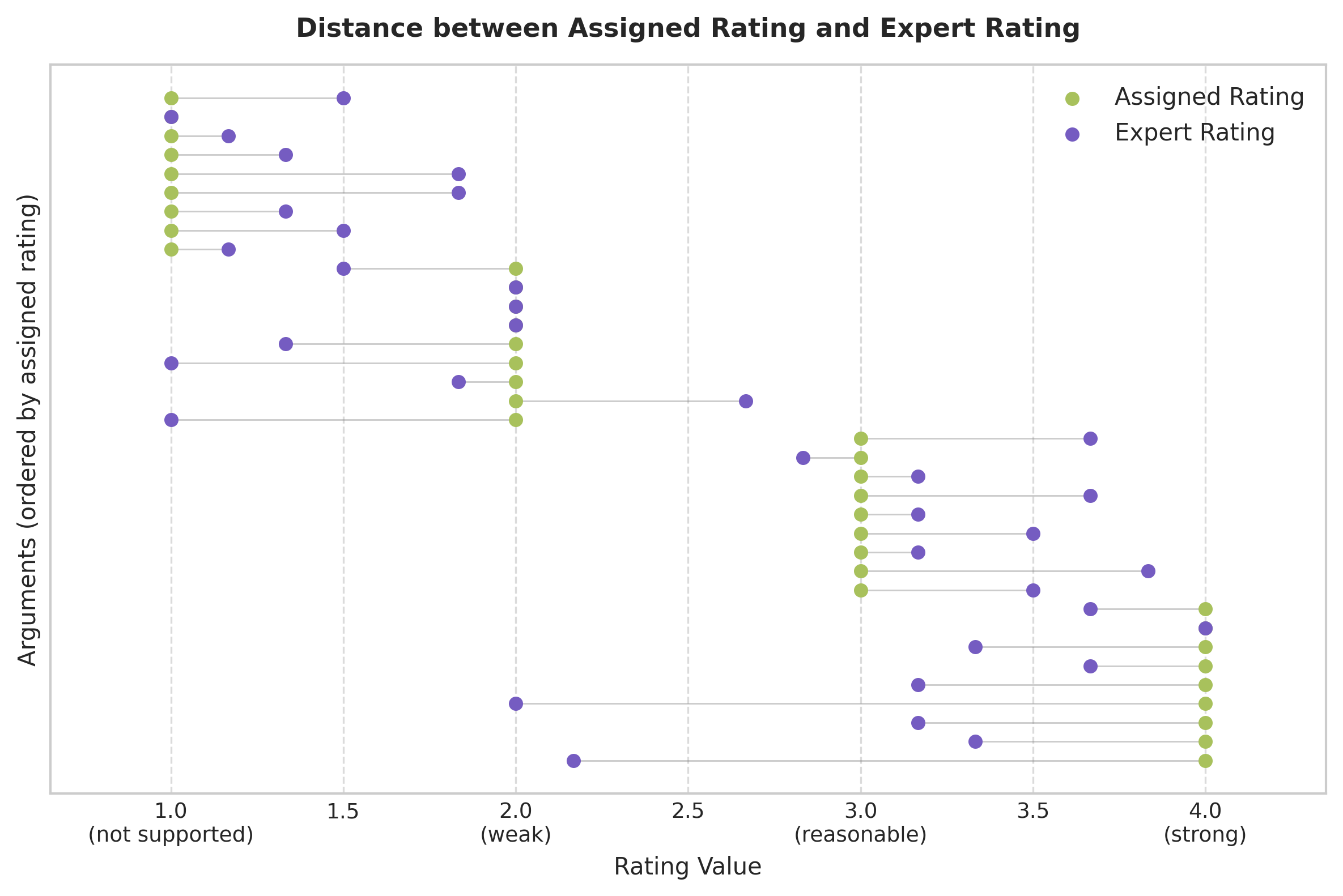}
    \caption{Distance between the label assigned to the argument before generating the context and the expert rating obtained manually rating the arguments when reading the whole generated context. The ratings given by the three experts have been averaged.}
    \label{fig:rating_manual}
\end{figure}

As illustrated in Figure \ref{fig:rating_manual}, while arguments that had to be \textit{not supported} were usually considered more positively, with values like 1.5, arguments that had to be \textit{weak} were often valued as lower than 2. In the same way, arguments that had to be \textit{strong} were rarely valued at 4 (top point on the scale), and arguments that were asked to be \textit{reasonable} tended to be labeled a bit above 3. This tendency left the middle part of the distribution (between 2 and 3), a bit less populated than the rest of the distribution.
In practice, this means that most arguments had a clear strength when all contextual information was available. 

Finally, we distributed the arguments we had in 5 sets of 6 arguments each, and kept two arguments aside. We did this division keeping in mind a balanced distribution of the sets in terms of ratings, topics, and schemes. The only \textit{argument from alternatives} was used as an example for a detailed step-by-step tutorial shown at the beginning of the experiment (Appendix \ref{app:instructions}), as it was illustrative and a scheme that just occurred one time. The statistics of these data can be found in Table \ref{tab:stats}, the sets of arguments can be found in Table \ref{tab:arguments}, and the contexts and full set of reference CQs are available in our online repository.

\subsection{Technical Implementation}

The platform for this study has been developed explicitly for this experiment. It features a simple interface where participants can keep track of how far in the experiment they are, as well as in which step (see screenshots in Appendix \ref{app:study}). The participants are only able to move forward, and they are not able to change any of their previous answers. The platform is hosted on one of our research group’s servers. 

The chatbot that answers the questions from the participant uses GPT-5.4 as backbone, and has the context information available. The implementation explicitly forbids the model from inventing any fact that is not contained in this context. The technical implementation as well as the prompt used can be found in Appendix \ref{app:chatbot}. A further evaluation of the chatbot answers was performed during the pilot study (Section \ref{sec:pilot}).

\subsection{Metrics}
\label{sec:metrics}

Two central features have to be measured in this study: the quality of the questions asked by the participants, and the quality of the rating given by these same participants. Additionally, metrics such as the change in rating and the engagement time help us understand how the participants interacted with the study. %

\subsubsection{Quality of the questions}
\label{sec:quality_questions}

Determining the quality of the questions has two steps: (1) deciding if a question is critical and (2) defining the aggregation metric that expresses the quality. 

\paragraph{Evaluating criticality} To evaluate if a question is critical, we use the set of reference CQs that has been thoroughly checked by experts for completeness in Section \ref{sec:ref_cqs}. We employ them to check if a question written by a participant is asking for any of the inferential vulnerabilities of the questions in the reference. We use GPT 5.4 for this step, following the approach described in Appendix \ref{app:evaluation_prompt}. The validity of this automated evaluation is ensured with a manual evaluation, performed by two expert annotators, who evaluated 200 random questions generated by the participants of the pilot study (Section \ref{sec:pilot}). The evaluation consisted of two steps. First, the annotator saw the argument and the question, and had to assess if the question was critical. Second, the annotator saw the argument, the question, and the reference questions, and had to assess if any of the reference questions matched the inferential vulnerability (a.k.a. the probing dimension) of one of the questions in the reference set. This involved asserting what kind of uncertainty or weakness of the argument the question is addressing and identifying if any of the reference questions is also asking about this weakness. 
This two-step evaluation allowed us to assess both whether the evaluation system worked and the list of reference questions was sufficiently exhaustive. 
For both evaluations (direct labeling and matching to a reference), the annotators had an inter-annotator agreement (IAA)\footnote{Calculated with Cohen's Kappa Coefficient \cite{cohen1960coefficient}} of 69.7 and 69.0 respectively (substantial agreement). This review resulted in 4 questions being removed, 9 questions being rewritten, and 1 question being added. Then, the labels generated by the direct labeling were compared to the ones outputted by the automated evaluation, resulting in 68.0 of IAA for both annotators. 
This substantial agreement provides preliminary evidence that the automated evaluation is suitable for the main analysis.

\paragraph{Percentage of critical questions (\%CQs)} The quality of the questions will be calculated as the percentage of questions asked that are labeled as \textit{critical} by our automated system.

\begin{equation}
    \%CQs(p, a) = \frac{N\_CQ{p,a}}{N\_Q{p,a}}*100
\end{equation} 

p: Participant

a: Argument

$N\_CQ{p,a}$: Number of questions asked by participant $p$ in argument $a$ that are critical

$N\_Q{p,a}$: Number of questions asked by participant $p$ in argument $a$

\subsubsection{Quality of the rating} 
For the quality of the rating, two metrics will be employed: \textit{accuracy of the rating} and \textit{convergence of participant's ratings}.

\paragraph{Accuracy of the rating (Acc.)} Accuracy will be computed as the normalized inverted Mean Absolute Error, which measures how close a participant's rating of an argument is to the gold rating. The score is normalized so that it ranges from $0.0$ (lowest accuracy / maximum error) to $1.0$ (perfect accuracy / zero error). 
In our scale of 1 to 4, maximum possible error will be 3. 

\begin{equation}
    Accuracy(p, a) = 1 - \frac{|R_{p,a} - GR_a|}{3}
\end{equation} 

$R_{p, a}$: The rating of participant $p$ in argument $a$ in step 3.

$GR_a$: The gold rating of argument $a$.

\paragraph{Convergence deviation of a rating (Conv.)} To evaluate how much a participant's individual rating aligns with the consensus rating of the group for that argument, we use the Absolute Distance from the Median. Since this is a distance measure, a lower rating means more convergence.

\begin{equation}
    Convergence\_Deviation{(p, a)} = |R_{p, a} - \tilde{\mu_a}|
\end{equation}

$\tilde{\mu_a}$: The median rating for argument $a$ across all participants in that group. 

\subsubsection{Additional Metrics} Two additional metrics will be useful for analysis: (1) how does the rating change from step 1 to step 3, and (2) how much time does the participant spend in step 2. 

\paragraph{Change in Rating ($\Delta R$)} The magnitude and direction of the change (shift) in a participant's assessment of an argument's strength after undergoing the second step (either chatting or clicking CQs).

\begin{equation}
    \Delta R(p, a) = R_{p,a,\text{after}} - R_{p,a,\text{before}}
\end{equation}

\paragraph{Engagement time (ET)} The total elapsed time in seconds a participant spends interacting with the system in step 2 (asking/clicking questions or reading context).

\begin{equation}
    ET(p, a) = t_{\text{end}} - t_{\text{start}}
\end{equation}

t: Time in seconds

\subsection{Pilot Study}
\label{sec:pilot}

Before launching the study, we performed a pilot study with 30 participants. This pilot study had the goal of testing the platform, the chatbot system, the evaluation method of the CQs, and the materials of our study. 

Regarding the chatbot system, a worrying pattern emerged: the accommodating nature of LLMs led them to frequently disclose the most critical information, even when participants had not explicitly requested it. To prevent this, the prompt was made more strict and few-shot examples were added for each argument (see the prompt in Appendix \ref{app:chatbot}). This tendency decreased from occurring in 42\% of cases to only 7\%, while the proportion of unanswered questions remained at approximately 20\% (i.e., responses such as 'I don’t have that information'). Because the tendency was not entirely eliminated, we examine its impact on the full study data in \ref{sec:influenced_NC}.

We did not find any remarkable issue regarding the platform or the study materials. The assessment of the evaluation method is described in Section \ref{sec:quality_questions}.

\subsection{Analysis Plan}

This study is guided by four hypotheses concerning the effect of CQs on argument assessment. Hypothesis 1 posits that the suggestion of CQs improves the accuracy and consistency of participants' argument evaluations; Hypothesis 2 predicts a continuous relationship between the proportion of CQs a participant engages with and the quality of their ratings; Hypothesis 3 concerns whether participants learn to generate better CQs during the intervention; and Hypothesis 4 examines whether this learning transfers to improved ratings. The following subsections report the tests of each hypothesis in turn, followed by the power analysis required for these tests. 

Beyond these analyses, we also examine seven complementary aspects of the participants' interaction with the experiment: (1) the role of participants' education level in learning performance, (2) the relationship between critical and influential questions, (3) the divergence between questions asked and questions clicked, (4) how ratings shifted across the questioning phase, (5) the interaction between engagement time and performance, (6) which argumentation schemes were more readily identified, and (7) participants' general feedback on the study. These exploratory analyses are intended to contextualize the hypothesis-driven findings rather than serve as independent confirmatory tests.

\subsubsection{H1} Direct effect of the suggested CQs on assessment quality (Phase 1 vs Phase 2). 

Firstly, we hypothesize that when participants are provided with suggested CQs and their answers (Phase 2 in experimental group), their argument strength assessments will be more accurate and more convergent across participants than in Phase 1, where they ask questions freely without suggestions.

We will compute each participant's accuracy and convergence deviation over their 6 Phase-1 arguments and their 6 Phase-2 arguments, and test for normality of the within-participant differences using Shapiro-Wilk. If normal, we will use a Paired t-test; if not, we will use a Wilcoxon Signed-Rank test. This will be run separately for accuracy and convergence deviation. We will also control for covariates using a Linear Mixed Model (LMM). For this LMM and for all the upcoming ones, the covariates will be: set of arguments (1, 2, 3, 4, 5), change in rating ($\Delta R$), and education (binary: university degree or not). 

To ensure the cause of this effect is the intervention, we will compare these results to the control group. We will compute difference in accuracy and convergence deviation for each participant in both groups, and compare those deltas between groups using a Mann-Whitney U test. We will also control the combined effect of group (control or experimental) and phase using another LMM. %

\subsubsection{H2} Continuous relationship between question quality and assessment quality. 

Secondly, we hypothesize that across all phases and both groups, there will be a positive continuous relationship between the percentage of questions a participant asks that are CQs for a given argument. This hypothesis treats each argument response as an individual observation and aims to show that question quality is a predictor of assessment quality regardless of experimental condition or phase. Data from the control group is equally valid here, as control participants also ask free questions and provide ratings for all their arguments. The data of the intervention phase of the experimental group is excluded, since this relation is already tested in H1. 

For the accuracy hypothesis, we will treat each argument response as an individual observation. For the convergence hypothesis, using the participant-level average serves as a stable proxy for a participant's overall information-seeking quality and critical thinking trait, smoothing out session-specific noise. This allows us to evaluate how a participant's general disposition to ask high-quality questions relates to their systemic ability to align with the consensus rating (the median).

We will use \%CQs as a continuous predictor of accuracy and convergence deviation, tested with Spearman correlation. %
To account for the non-independence of observations (same participant appears multiple times), we will run a LMM with participant as a random effect as a robustness check alongside the Spearman correlation. For this LMM, we include engagement time (ET) as a covariate, as a proxy to overall engagement.\footnote{Note engagement time could not be included as a covariate in H1 because the time spent in step 2 of the intervention in the experimental group was shorter by design, as it consisted in clicking instead of writing. }

\subsubsection{H3} Learning to ask CQs (Phase 1 vs Phase 3).

Thirdly, we conjecture that exposure to suggested CQs during Phase 2 will lead participants to formulate higher-quality CQs autonomously in Phase 3 compared to Phase 1. This improvement will be significantly greater than the natural evolution observed in the control group between their first and last blocks of arguments, ruling out practice effects as an alternative explanation.

We will compute \%CQs per participant per phase (Phase 1 and Phase 3 for the experimental group; first and last 6-argument block for the control group). Within the experimental group, we will test the difference between Phase 1 vs Phase 3 using a Wilcoxon Signed-Rank. We will then compute difference in \%CQs for each participant in both groups, and compare those deltas between groups using a Mann-Whitney U test. We will control for covariates using an LMM. %

\subsubsection{H4} Transfer of learning to assessment quality (Phase 1 vs Phase 3, contingent on H2 and H3).

Finally, it is safe to postulate that, if participants learned to ask questions with a critical value (H3 confirmed), and a higher percentage of CQs was associated with a better assessment (H2 confirmed), the participants' assessments in Phase 3 will be more accurate and more convergent than in Phase 1, and this improvement will exceed that of the control group over the equivalent period. For this hypothesis, we will perform the same tests as in H1. %

\subsubsection{Power Analysis}

Sample size requirements were determined using G*Power 3.1 \cite{faul_gpower_2007} with $\alpha$ = 0.05 and a target power of 0.80. Given the exploratory nature of this study and the absence of directly comparable prior work, we conducted power analyses for a medium effect size (d = 0.5).

H1 involves two comparisons. The first is a within-subject paired comparison between Phase 1 and Phase 2 within the experimental group%
, for which a paired t-test requires 34 participants. %
The second comparison tests whether this improvement exceeds the equivalent change in the control group, requiring an independent samples t-test on the Phase 1 to Phase 2 delta between groups. Required sample sizes per group are 64. %

H2 examines the continuous relationship between question quality and assessment accuracy across all argument responses from both groups, treating each individual argument response as an observation. As each participant evaluates 18 arguments, with the H1 requirement of 128 participants, this would result in a nominal sample size of (128 $\times$ 18) observations. However, these observations are not statistically independent because responses are nested within participants. %
Because conventional power analyses implemented in G*Power assume independent observations, they are not directly applicable to this repeated-measures mixed-effects design. Consequently, no separate a priori power analysis was conducted for H2.

H3 and H4 share the same structure as H1. %
Required sample size for the independent samples tests is therefore again 64 per group. %

Based on these analyses, and to account for possible recruitment issues, a total sample of 200 participants (100 per group) was targeted. For both within-subject and between-group comparisons, this sample provides near-ceiling power (power $\approx$ 0.98 and $\approx$ 0.94, respectively) to detect medium effects (d = 0.5). %

\subsection{Participant Recruitment}

For the study, we recruited 201 participants using the recruitment platform Prolific. We paid each participant \pounds 8 for their participation, which lasted a median of 39 minutes ($\sim$ \pounds 12 per hour). We balanced participants by sex and education level (university degree vs not), and required them to be native English speakers, over 18, and residents in the United Kingdom. The language requirement was chosen to prevent performance issues due to language barriers. A minimum response success rate of 90\% in previous Prolific studies was required to ensure data quality.

\section{Results}
\label{sec:results}

Having described the experimental setup and analysis plan, we now turn to the outcomes of the study. We begin with descriptive statistics characterizing the obtained data, then report the results of the hypotheses tests (H1–H4), followed by a set of exploratory analyses that further characterize participants' interaction with the experiment.

\subsection{Descriptive Statistics}

The study was conducted between the 27th of May and the 30th of June 2026. The participants were between 18 and 73 years of age (M = 35.57, SD = 11.7) and, according to the self-reported gender, 97 were women, 103 were men, and 1 was undisclosed. 46.7\% of the participants had university degrees. A detailed breakdown of demographics for participants is shown in Appendix \ref{app:demographics}. Unfinished submissions, submissions where participants had been trying to give their opinions instead of asking questions (4 in total), and one AI-generated submission were excluded from the study. Since the exclusion of the unfinished was done during recruitment, we still achieved our goal of 200 valid submissions motivated by the power analysis.

From these submissions, 103 were part of the experimental group, while 98 were part of the control group. Their participation resulted in 9,917 questions asked to the chat, of which 179 were flagged as not being questions about the context. Additionally, 2,161 CQs were clicked during the intervention phase. Regarding the questions asked, 37.7\% of them were labeled by our automated system as CQs, and 48.1\% were flagged by the participants as influencing their rating. %

\begin{figure}[h]
    \centering
    \includegraphics[width=0.9\linewidth]{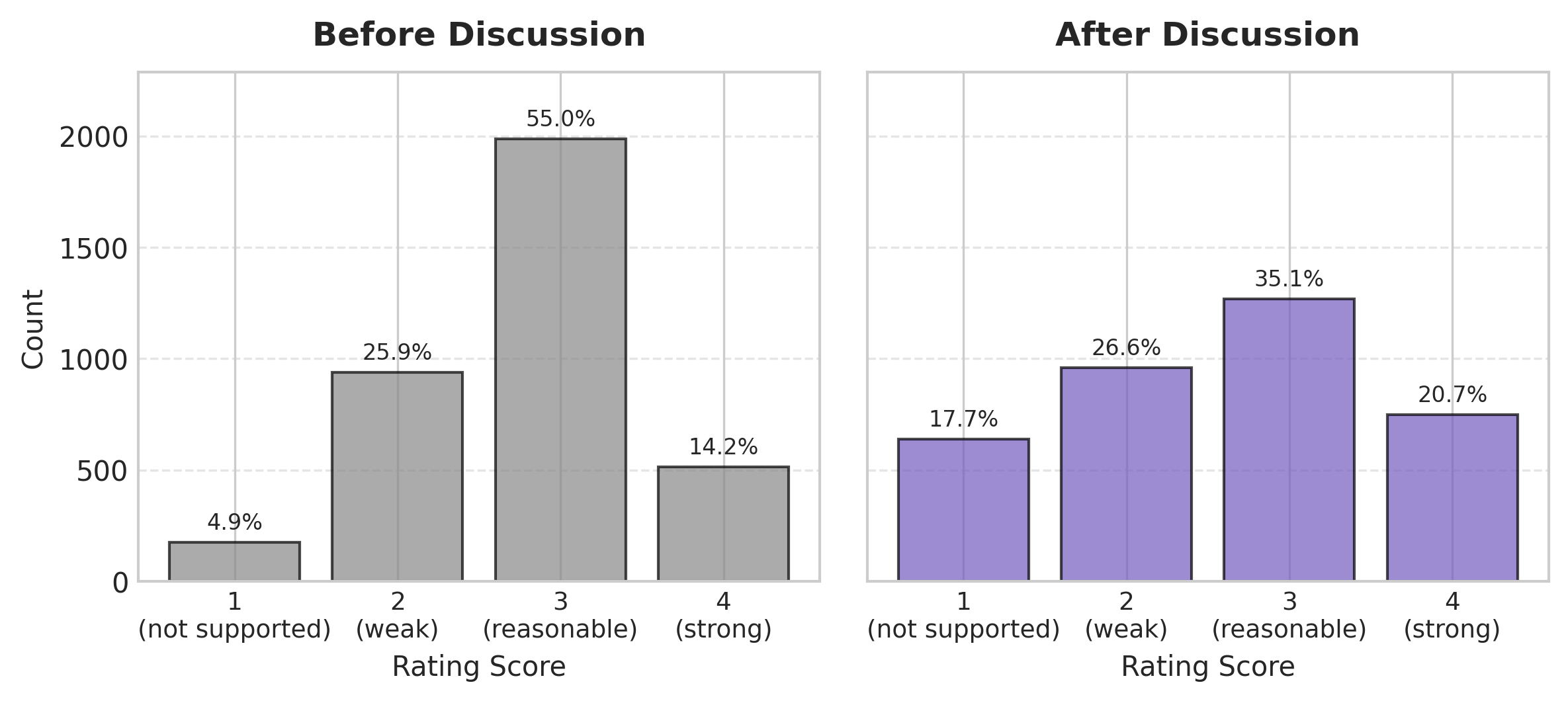}
    \Description{Distribution of the participant's ratings before and after the questioning step across all sessions.}
    \caption{Distribution of the participant's ratings before and after the questioning step (step 2) across all sessions.}
    \label{fig:rating_dist}
\end{figure}

The distribution of the ratings both before and after the questioning step can be found in Figure \ref{fig:rating_dist}. This figure shows that, while participants tended to start their ratings in the middle of the scale, rating the vast majority of them as "reasonable" (i.e., 3), the answers spread the distribution of the ratings, specially to rating the arguments as either "weak" or "strong" (2 or 4), with fewer reaching the "not supported" (1) rating. 

The participants took, on median, 39 minutes to complete the study (M=43.2, SD=18.6). This time was distributed between the 18 arguments and the 3 steps of each argument, step 3 always being the fastest, and step 2 the one that took longer. Step 1 had a high variability of time spent, because participants usually took a lot of time to understand the first arguments, and this time kept reducing as they got used to the experiment dynamics. %

In Table \ref{tab:performance_statistics_summary}, we report the results per phase and group of the main metrics of this study: accuracy of the ratings (Acc), convergence deviation of the ratings (Conv), and percentage of critical questions asked (\%CQs). These results are used to test each of the hypotheses in the upcoming sections.

\begin{table}[htbp]
\small
\centering
\resizebox{\textwidth}{!}{
\begin{tabular}{lcccccccccc}
\toprule
 & \multicolumn{3}{c}{\textbf{Phase 1 (Pre-intervention)}} & \multicolumn{3}{c}{\textbf{Phase 2 (Intervention)}} & \multicolumn{3}{c}{\textbf{Phase 3 (Post-intervention)}} & \textbf{Duration} \\
\cmidrule(lr){2-4} \cmidrule(lr){5-7} \cmidrule(lr){8-10}
\textbf{Group} & \textbf{Acc} ($\uparrow$) & \textbf{Conv} ($\downarrow$) & \textbf{CQ (\%)} & \textbf{Acc} ($\uparrow$) & \textbf{Conv} ($\downarrow$) & \textbf{CQ (\%)} & \textbf{Acc} ($\uparrow$) & \textbf{Conv} ($\downarrow$) & \textbf{CQ (\%)} & \textbf{(min)} \\
\midrule
\textbf{Experimental} & 0.70 & 0.70 & 40.27\% & \textbf{0.76} & \textbf{0.58} & - & 0.72 & 0.67 & 39.58\% & 43.55 \\
\hspace{1em}\small{$\pm$ SD} & \small{$\pm$0.10} & \small{$\pm$0.27} & \small{$\pm$16.22} & \small{$\pm$0.09} & \small{$\pm$0.23} & - & \small{$\pm$0.10} & \small{$\pm$0.27} & \small{$\pm$17.55} & \small{$\pm$17.76} \\[0.3em]
\textbf{Control}    & 0.70 & 0.72 & 42.58\% & 0.71 & 0.70 & 38.29\% & 0.70 & 0.65 & 43.53\% & 47.72 \\
\hspace{1em}\small{$\pm$ SD} & \small{$\pm$0.10} & \small{$\pm$0.28} & \small{$\pm$18.80} & \small{$\pm$0.10} & \small{$\pm$0.27} & \small{$\pm$18.45} & \small{$\pm$0.11} & \small{$\pm$0.26} & \small{$\pm$17.68} & \small{$\pm$36.48} \\
\bottomrule
\end{tabular}}
\caption{Performance metrics (accuracy, convergence deviation, and \% of CQs) and session duration across phases by group. Values are presented as Mean $\pm$ SD.}
\label{tab:performance_statistics_summary}
\end{table}

\subsection{H1: Direct effect of the suggested CQs on assessment quality (Phase 1 vs Phase 2).}

Across the two metrics of interest (accuracy and convergence deviation), the results provide strong support for the hypothesis that the suggested CQs help participants be more accurate in their ratings, and more limited support for the hypothesis that the suggested CQs bring their ratings closer. 

Looking at the data, accuracy improved significantly in the experimental group from the pre-intervention phase to the intervention phase (0.6974 → 0.7631, paired t-test t = 5.944, p $<$ .0001), and this significance was preserved when controlling for covariates in the LMM (coef = .053, p $<$ .0001). This improvement was significantly larger than in the control group ($\Delta=0.0657$ vs. $\Delta=0.0118$, Mann-Whitney U = 6322.0, p = .0020), a result corroborated by a significant Group×Phase interaction in the LMM (coef = .043, p = .0053). These results indicate that the accuracy gain is attributable specifically to the CQ intervention rather than to repeated exposure to the task. 

Convergence also improved significantly (lower is better) within the experimental group (0.6990 → 0.5785, paired t-test t = -4.036, p = .0001, LMM coef = -0.123, p = .0001). The LMM testing Group×Phase interaction was also significant (coef = -0.103, p = .0415), suggesting an intervention-specific effect here as well. However, the Mann-Whitney U test on convergence deltas did not reach significance (U = 4317.0, p = .0766), so the exclusivity of this effect to the experimental group is not as firmly established as it is for accuracy: the two tests point in the same direction but disagree on statistical significance. %

Taken together, the data supports the claim that suggested CQs make participants more accurate, and offer suggestive but not fully conclusive evidence that they also make participants converge more closely with the group median.

\subsection{H2: Continuous relationship between question quality and assessment quality.}
\label{sec:h2}

Across both accuracy and convergence deviation, the data reveals a statistically significant positive relationship between the percentage of CQs a participant asks and the quality of their argument assessments. 

For accuracy, the Spearman correlation shows this pattern ($\rho$ = .0711, p = .0001): participants who ask a higher percentage of CQs tend to rate arguments more accurately. While the relationship looks weak, it persists in the LMM controlling for participant as a random effect (coef = .0039, p = .0021), and it remains essentially unchanged once covariates are added (coef = .0036, p = .0036), suggesting the \%CQs effect is not being absorbed or explained away by these other variables. 

A parallel pattern holds for convergence: the negative Spearman correlation ($\rho$=−.0530, p = .0037) shows that participants who ask a higher proportion of CQs land closer to the group median, and this relationship survives largely intact in the fully-covaried model (coef = −.002, p = .0272). 

In both models, two covariates emerge as significant predictors on their own: Change in Rating is negatively associated with both accuracy (coef = −.0306, p $<$ .0001) and convergence (coef = -.0642, p $<$ .0001), while Engagement Time shows a positive association with accuracy (coef = .0002, p = .0001) but a negative association with convergence (coef = -.0004, p = .0026). %

Change in Rating shows the direction and magnitude of the shift between the rating participants give before and after the questioning phase. This negative association shows that people who lowered their rating tended to be more accurate, suggesting participants had a tendency of overrating the argument before asking, and therefore lowering their rate after the questioning phase improved their accuracy. This pattern is not observed for convergence. Change in Rating is further analysed in Section \ref{sec:rating_change}.

Regarding Engagement Time, the significant result suggests that participants who took more time to ask questions performed better both in terms of accuracy and convergence. While this result does not come as a surprise, we further investigate the effect of Engagement Time in Section \ref{sec:engagement_time}.

\subsection{H3 and H4: Did participants learn how to ask CQs during the intervention? If so, did this improve their rating?}

While our intervention was short (6 arguments) we hypothesized that participants might already learn, to some extent, how to ask questions that are critical from reading the suggested CQs.

This effect was not supported by the obtained data. Contrary to our hypothesis, exposure to suggested CQs during Phase 2 did not lead to a measurable improvement in participants' ability to autonomously formulate CQs in Phase 3. Within the experimental group (N = 103), the percentage of CQs asked remained statistically unchanged between Phase 1 (M = 40.27\%, SD = 16.22\%) and Phase 3 (M = 39.58\%, SD = 17.55\%; Wilcoxon signed-rank test, W = 2644.0, p = .9109; paired t-test, t = −0.4276, p = .6698). A parallel null pattern was observed in the control group (N = 98), whose \%CQs also did not differ significantly between their first and last argument blocks (M = 42.58\% vs. M = 43.53\%; W = 2050.5, p = .8664; t = 0.4335, p = .6656), confirming that no meaningful practice effect emerged in the absence of intervention either. In the same line, the between-groups comparison showed no significant difference between the experimental group (M = −0.69\%, SD = 16.44\%) and the control group (M=0.94\%, SD = 21.52\%; Mann-Whitney U = 4960.0, p = .8338; Welch's t = −0.6031, p = .5472). %

LMMs confirmed this null result: neither the main effect of Phase (coef = .1915, p = .9208) nor the Group × Phase interaction (coef = -1.1132, p = .6866) reached significance. However, most interestingly, education level (holding a university degree) emerged as significant covariate (coef = 5.438888, p = .0057). 

This significant covariate suggests participants with a university degree had a different learning pattern than those who did not. In particular, we observe that while both participants with no university degree and participants with a university degree in the control group did not improve their performance in the post-intervention, participants with a university degree in the experimental group did slightly improve their CQs in the post-intervention phase. This result is further analysed in Section \ref{sec:education}.

In sum, the brief exposure to suggested CQs during Phase 2 was insufficient to produce durable, transferable improvements in unassisted CQs generation. This null finding may reflect a dissociation between the skill of using CQs for evaluation (which H1 and H2 supported) and CQ generation, which appears to require either a stronger dose of exposure or a more explicit training than the current design allowed. 

Since H3 was not supported, H4 is interpreted here as an independent empirical question about assessment gains, rather than confirmation of the proposed CQ-generation-to-assessment causal chain. On this independent basis, H4 was also not supported. Accuracy improved numerically in the experimental group from Phase 1 (M = 0.697) to Phase 3 (M = 0.718), but the change was not significant (paired t = 1.73, p = .086), nor did it exceed the control group's own gain ($\Delta$ exp = .021 vs. $\Delta$ control = 0.008; Mann-Whitney U = 5233.5, p = .6518); the LMM confirmed no Group $\times$ Phase interaction (coef = .0157, p = .3661). 
Convergence followed a similar pattern: deviation decreased in both groups ($\Delta$ exp = −.029; $\Delta$ control=−.071), with the control group improving more, and no significant within-group change (t = -0.768, p = .427), between-group difference (U = 5535.0, p = .237), or interaction effect (coef = .053, p = .303). Together with the null H3 result, these findings indicate no measurable exclusive transfer of the intervention to either independent CQs generation or assessment quality.

\subsection{Exploratory Analyses}
\label{sec:analysis}

In this section, we analyse the data in detail, which allow us to understand better what challenges participants faced when taking part in this study. %

\subsubsection{Learning Effects by Education Level}
\label{sec:education}

\begin{figure}[h]
    \centering
    \includegraphics[width=0.9\linewidth]{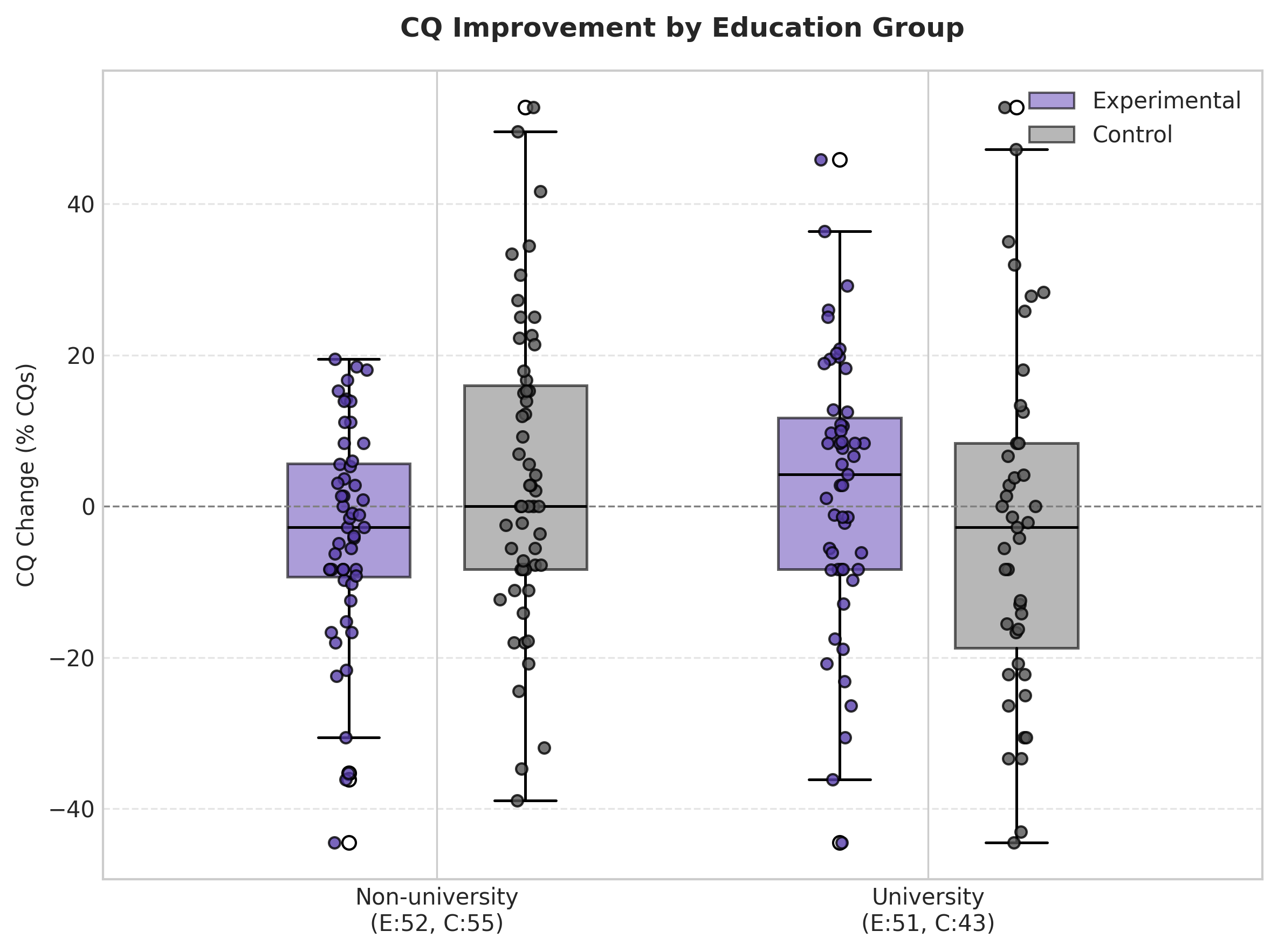}
    \caption{Change in percentage of CQs between post-intervention (phase 3) and pre-intervention (phase 1) by education level and experimental group. Non-university covers participants with secondary school and higher secondary; University covers university degree, master and doctorate.}
    \Description{Change in percentage of CQs between post-intervention (phase 3) and pre-intervention (phase 1) by education level and experimental group. Non-university covers participants with secondary school and higher secondary; University covers university degree, master and doctorate.}
    \label{fig:education}
\end{figure}

Given that education emerged as a significant covariate in H3 (coef = 5.44, p = .0057), we conducted a post-hoc exploratory analysis to examine whether the effect of the intervention on question quality (\%CQs) varied by participants' education level. As Figure \ref{fig:education} shows, while questions from participants without a university degree in the experimental group deteriorated 3.5 percentage points in the post-intervention phase, university-educated participants showed an improvement of 2.2 percentage points. This pattern was not observed in the control group, where both subgroups deteriorated, which is consistent with the improvement being related to the intervention.

To further analyse this, we perform the same statistical tests as in H3, but this time to compare the performance of the University-educated and Non-university-educated participants. The change of neither subgroup in the experimental group reached significance on its own (university: paired t-test p = .3841; non-university: p = .0820), and the between-subgroup comparison of these differences approached but did not cross the conventional threshold of 0.05 (Mann-Whitney U p = .0765).

To test whether education specifically moderates the intervention effect, as opposed to moderating change over time more generally, we fit a LMM with a three-way Education\texttimes Phase\texttimes Group interaction, controlling for engagement time and argument set, with participant as a random effect. This interaction was significant (coef = 12.46, p = .0238), indicating that the divergence between education groups was itself conditional on assignment to the experimental condition. This suggests that the improvement of the university-educated group may be specific to exposure to the intervention rather than a general feature of repeated exposure to the task. 

We emphasize that this analysis was not pre-registered and should be treated as hypothesis-generating. The individual within-group and between-group tests were not significant in isolation and did not have enough statistical power to detect a moderate effect ($N<64$ for all groups). This significant three-way interaction, while suggestive of a moderated learning effect, warrants confirmation in a study designed and powered specifically to test it. 

Remarkably, our initial demographic questions included asking about having previous education on formal logic. While we did not require this from our participants, nor did we try to recruit people with this background, 29 participants indicated they had some kind of formal logic education, 16 being in the control group, and 13 in the experimental. For 16 of the cases, they reported having taken \textit{a short critical thinking course}. While, given the small group, we do not observe substantial differences in the overall performance nor in their improvement from Phase 1 to Phase 3, 4 of these participants appear in the 10 top-performing participants regarding question quality, reaching an overall percentage of 76.92\%, 74.19\%, 73.61\%, 68.75\% CQs throughout all the phases, exceeding by far the average performance by participant (38.35\%). %

\subsubsection{Investigating the Gap between Critical Questions and Influencing Questions}
\label{sec:influenced_NC}

An intriguing result of this study was the big mismatch between questions that were identified as \textit{critical} by our automated system and what the participants identified as \textit{influencing questions} in the checkbox of step 3. Participants identified 48.08\% of their questions (4,447 questions in total) as \textit{influencing}, while our evaluation system identified 37.73\% of their questions as \textit{critical} (3,490 questions in total). The confusion matrix between these classifications can be found in Table \ref{tab:influencing_critical}.

\begin{table}[h]
\centering
\begin{tabular}{l|cc|c}
\hline
 & \textbf{Critical} & \textbf{Not Critical} & \textbf{Total} \\
\hline
\bf Influencing & 2,181 & 2,266 & 4,447 \\
\bf Not Influencing  & 1,309 & 3,493 & 4,802 \\
\hline
\bf Total             & 3,490 & 5,759 & 9,249 \\
\hline
\end{tabular}
\caption{Contingency table of influencing status and criticality.}
\label{tab:influencing_critical}
\end{table}

While questions can be critical (have the potential to reveal information that changes the strength of the argument) and not influential for a specific context (e.g. the information provided simply confirms the relevance of the premises), a question that a participant identified as influencing but was classified as not critical is either (1) an error in the automated evaluation, (2) an error of the chatbot, that might have generated an answer containing critical information even if not requested to (a tendency identified in Section \ref{sec:pilot}), or (3) an over-interpretation from the participant, who might have identified a piece of information as changing the strength of an argument when it was not the case. In all cases, this is valuable information so we performed a manual analysis of these questions.

Since these are 2,266 questions and we observe these questions are the same questions for many participants, we simplify the analysis by clustering questions that ask about the same aspect of a given argument. Pairwise semantic distances between questions within each argument are computed using a Cross-Encoder model (\textit{cross-encoder/stsb-roberta-large}). The resulting distance matrices are clustered using Agglomerative Clustering with a linkage distance threshold of 0.5 to identify semantic question groups and their corresponding medoids. This results in 414 clusters, which represent the 68.61\% of the influencing-non-CQs. We focus in these 414 medoids in the analysis. 

The manual analysis of these questions reveals that 81.5\% of the non-critical-influencing cases are due to participants being influenced by answers that did not directly challenge the arguments' strength, with evaluation-related errors being 9.5\%, and chatbot errors 10\%. 
The most common pattern we observe consists in  participants asking questions that do not try to evaluate the argument, but rather to decide the best course of action in the situation. For this reason, instead of seeking weak spots in the argument, the participants look for new arguments or evidences that support a certain course of action. 

The largest example of this issue happened in argument 7291: "\textit{For a full day of classes without charging, choosing the long-battery model makes the most sense.}", which occurred under the situation "\textit{Avery, a classmate of yours, is wondering if they should buy laptop A with long battery life or laptop B with stronger graphics. Morgan, another classmate, argues:}". In 38 of the 103 cases in which this argument was presented to a participant in a questioning phase, the participant asked something similar to "\textit{Does Avery need strong graphics?}". This question does not give any information about the validity of the argument, since the argument does not even mention graphics. The relevance of graphics could, indeed, be relevant for Avery's decision, but not for the strength of this particular argument, which is built on the premise that Avery needs long battery for their classes. %

We find other examples in arguments about purchase decisions, where participants often asked about the item's price. Such questions were critical if the argument actually hinged on cost. However, if the argument was about healthiness or time efficiency, asking about price did not necessarily challenge the reasoning, it simply looked for new arguments to justify a decision.

\subsubsection{Relation between Clicked CQs and Written CQs}

\begin{figure}[h]
    \centering
    \includegraphics[width=1\linewidth]{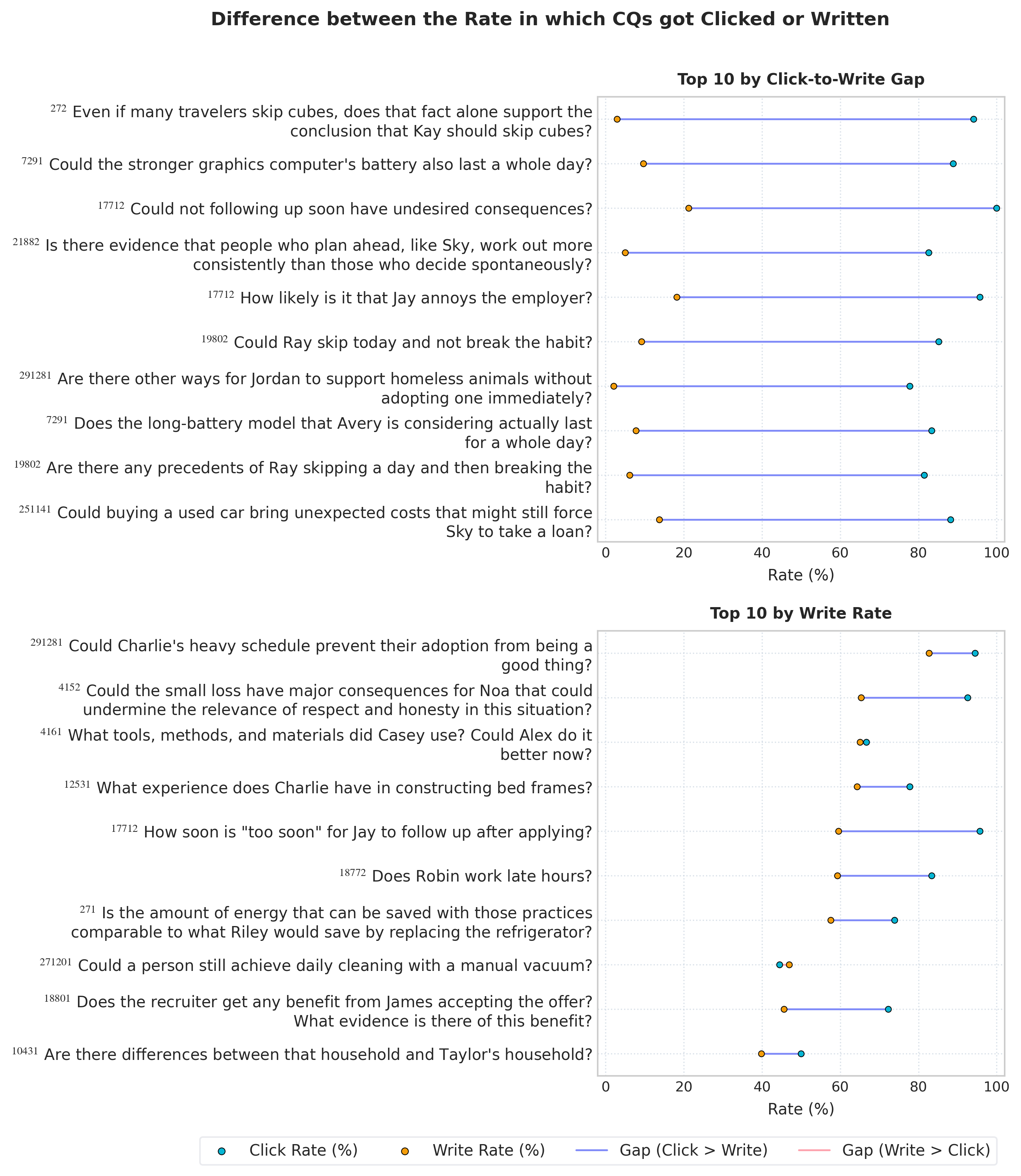}
    \caption{Distance between the rate in which a question has been written (in the chatting step) and the rate in which a CQ has been clicked (during intervention). The top plot shows the 10 CQs with a bigger click-to-write gap, while the bottom plot shows the 10 CQs that have been written the most. The IDs preceding the questions indicate their corresponding arguments, which can be found in Table \ref{tab:arguments}.  }
    \label{fig:gap}
\end{figure}

A compelling question in this study is whether participants actually used the suggested CQs in ways they had not considered when generating questions themselves. That is, did participants prioritize the same pieces of information when they had to formulate the questions independently as when they were presented with the full set of CQs and only had to select four? Since the reference set of CQs serves both as the suggested CQs in the intervention and as the reference questions for evaluation, this relationship can be examined directly.

When comparing how often were CQs clicked and how often were they written, we observe that 27 (of the 182 unique) CQs that were clicked over 75\% of the times, were asked less than 25\% of the times. %
In Figure \ref{fig:gap}, the questions with the biggest click-to-write gap are shown. The second CQ of this plot ("\textit{Could the stronger graphics computer's battery also last a whole day?}) is part of the laptop argument we commented in Section \ref{sec:influenced_NC} (argument 7291): "\textit{For a full day of classes without charging, choosing the long-battery model makes the most sense}". This question was clicked 88.9\% of the times, but it was barely asked 9.71\%. This question is probably not the first thing that comes to mind, but it is a gap in knowledge that could completely invalidate the argument, as it targets the battery. When participants see it suggested, the weakness seems to become clearer.

In the bottom of Figure \ref{fig:gap} the questions that were written the most are shown. In most cases, questions that were asked often were clicked even more often. We only find one case where a question was written more often than clicked, although the gap is very small. The question "\textit{Could a person still achieve daily cleaning with a manual vacuum?}" was asked in 46.94\% of the cases for argument 271201: "\textit{Health guides say frequent vacuuming reduces dust, and robots make daily cleaning more likely}". However, when they got the questions suggested, participants' attention shifted towards the strongest claim of the argument: that dust harms health. In consequence, the question "\textit{Does house dust harm Robin's health? What evidence supports that claim? How much dust is considered unhealthy?}" is clicked 61.1\% of the times, 18 percentage points more than the question about daily cleaning.

\subsubsection{Effects of Rating Change}
\label{sec:rating_change}

During the experiment, participants were required to rate each argument twice. This design had the intention of forcing the participant to think through the argument before and after having asked questions. While the inclusion of the two ratings was done for design purposes, it also gives valuable information on the participant's interaction with the experiment. %

\begin{figure}[h]
    \centering
    \includegraphics[width=0.8\linewidth]{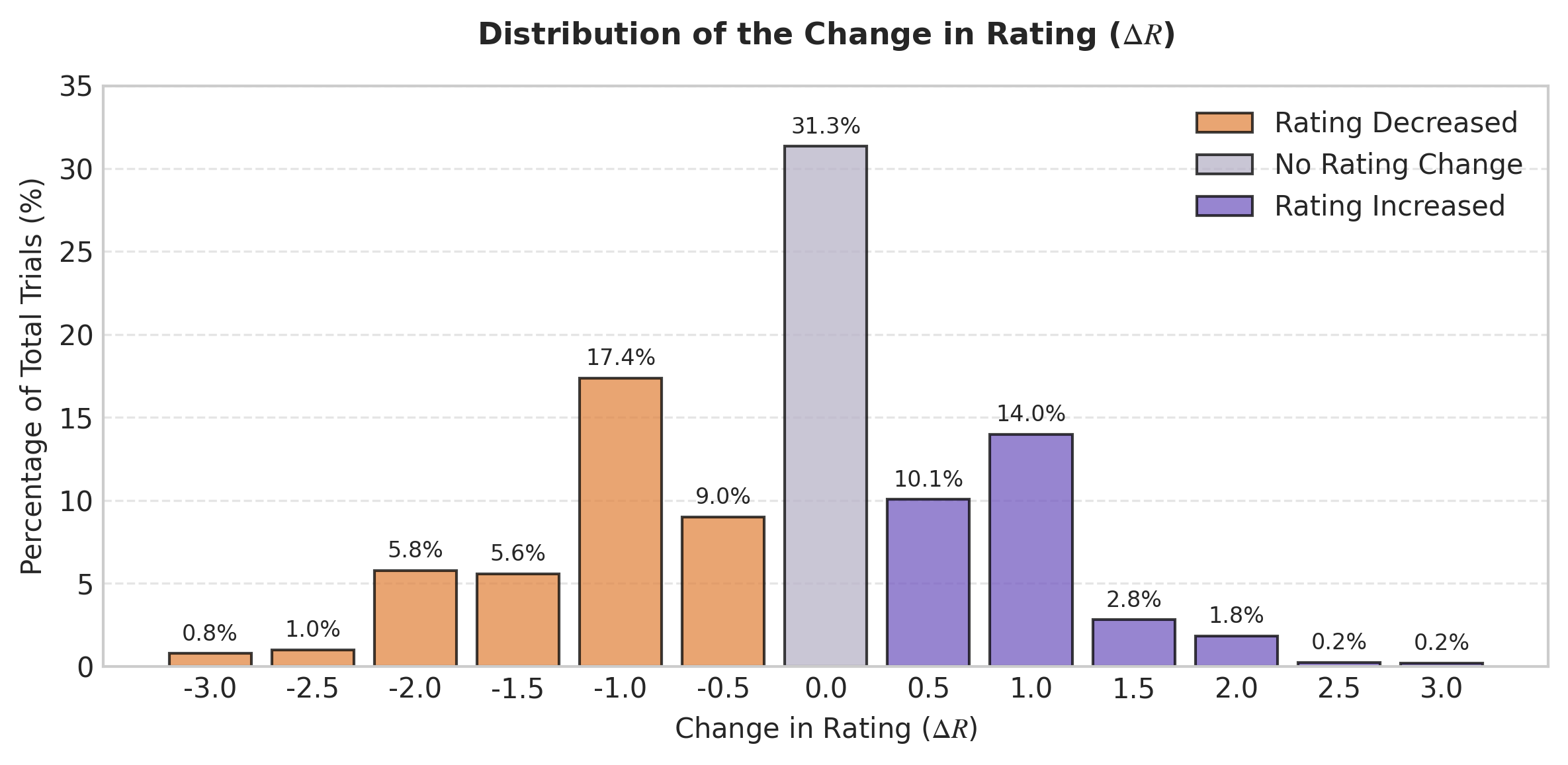}
    \caption{Distribution of the change in rating. The plot shows the percentage of times participants increased or decreased their rating after the questioning step. }
    \label{fig:change}
\end{figure}

\begin{figure}[h]
    \centering
    \includegraphics[width=1\linewidth]{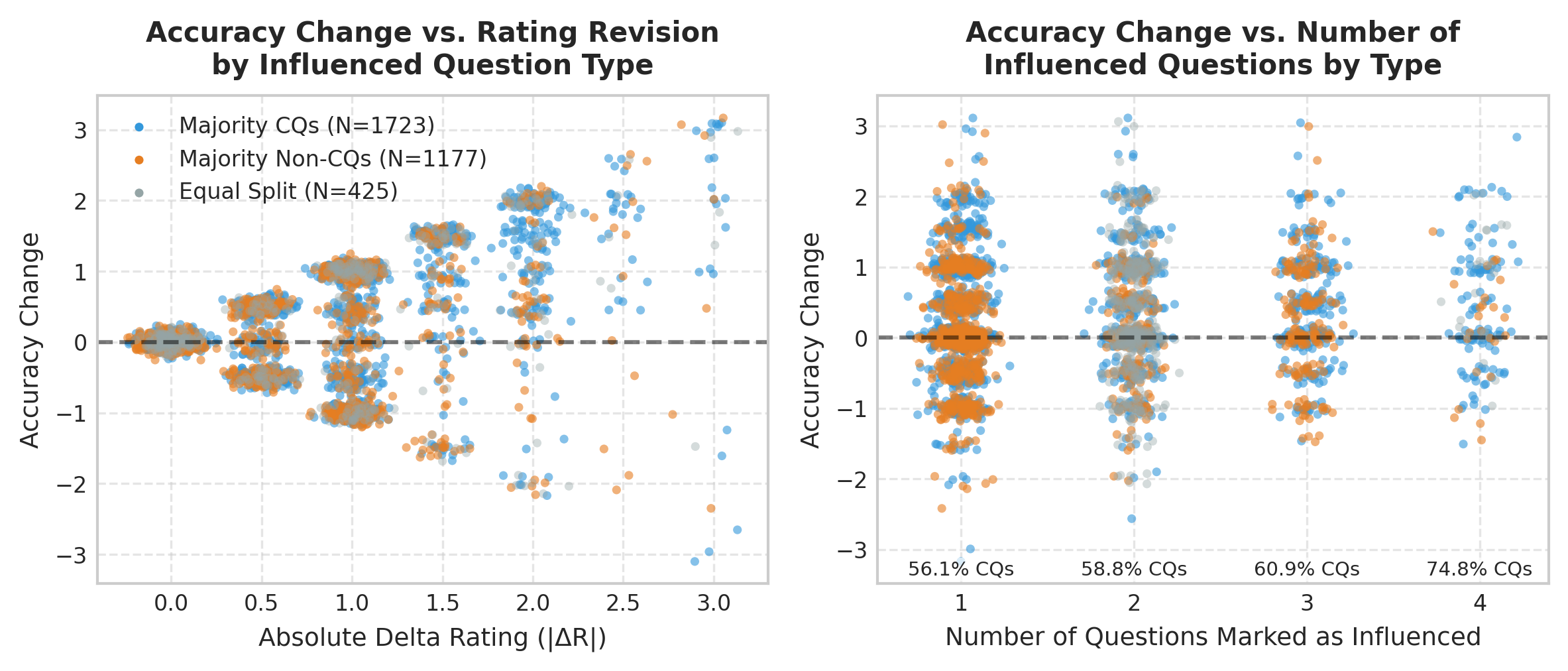}
    \caption{Both plots show the change in accuracy resulting from their change in rating (error before - error after). Blue dots show the trials in which the participant marked as influencing mainly CQs. Orange dots show the trials in which most influencing questions were not CQs. Grey dots show ties. The left plot compares the accuracy change to the absolute delta rating, showing both the correlation between larger change in rating an a beneficial accuracy change, and the co-occurrence of larger positive changes with participants having labeled as influencing mainly CQs. The right plot shows the relation between accuracy change and the number of questions that influenced the participants, showing that when participants marked 4 questions as influencing these were CQs in 74.8\% of the times. }
    \label{fig:delta_change}
\end{figure}

Of the 3,618 arguments the participants rated (201 $\times$ 18), in 68.66\% of them the participants changed their rating after the questioning phase. The median change for all participants was of 72.2\% of the arguments, but 2 participants changed their rating 100\% of the times, while 2 participants did it less than 4 times. As seen in Figure \ref{fig:change}, the distribution of rating changes is discrete and exhibits a slight negative skew. While the overall envelope resembles a bell curve, the distribution exhibits a clear integer bias: full-step changes (e.g., $\Delta R = \pm 1.0, \pm 2.0$) occur more frequently than half-step changes (e.g., $\Delta R = \pm 0.5, \pm 1.5$), creating a sawtooth pattern. 
57.6\% of the changes were negative (lower rating), while 42.4\% were positive (higher rating). From all the rating changes, 60.87\% of them brought the rating of the participant closer to the gold rating. However, in 36.15\% of the cases, the change brought them further from the gold rating.

Looking again at the questions the participants selected as \textit{influencing}, when these questions were mostly critical, they caused a beneficial change in 48.8\% of the cases, a harmful one in 22.8\%, and a neutral one in 28.4\% (see Figure \ref{fig:delta_change}). For non-CQs, the change was beneficial in only 35.7\% of the cases, harmful in	28.1\%, and neutral in 36.2\%. We also see a pattern relating how many questions the participants labeled as \textit{influencing} and the benefits they got from them: Figure \ref{fig:delta_change} illustrates that when participants asked 4 influencing questions, in 74.8\% of the cases these were CQs.  

Finally, 124 arguments rated by 63 unique participants changed their rating without selecting any question as having influenced them. This change is anecdotic in most cases (most participants just did this once or twice) and can be due to forgetting their initial rating, or due to forgetting to highlight any of the questions as having influenced them. We do not observe any pattern regarding these cases. %

\subsubsection{Effects of Engagement time}
\label{sec:engagement_time}

Since this was an online paid experiment, participants could have had incentives to rush through the experiment without much engagement. For this reason, the time spent asking questions is an interesting variable to take into account. 

Engagement time (ET) was found to be significant in all the covariate analysis in H2, independently predicting both accuracy and convergence (Acc: coef = 0.000230, p = .0001; Conv: coef = -0.000417, p = .0026). Therefore, we can confirm that the time spent in step 2 has an impact on the quality of the rating, which works through mechanisms not related to the question quality. 

\begin{figure}[h]
    \centering
    \includegraphics[width=1\linewidth]{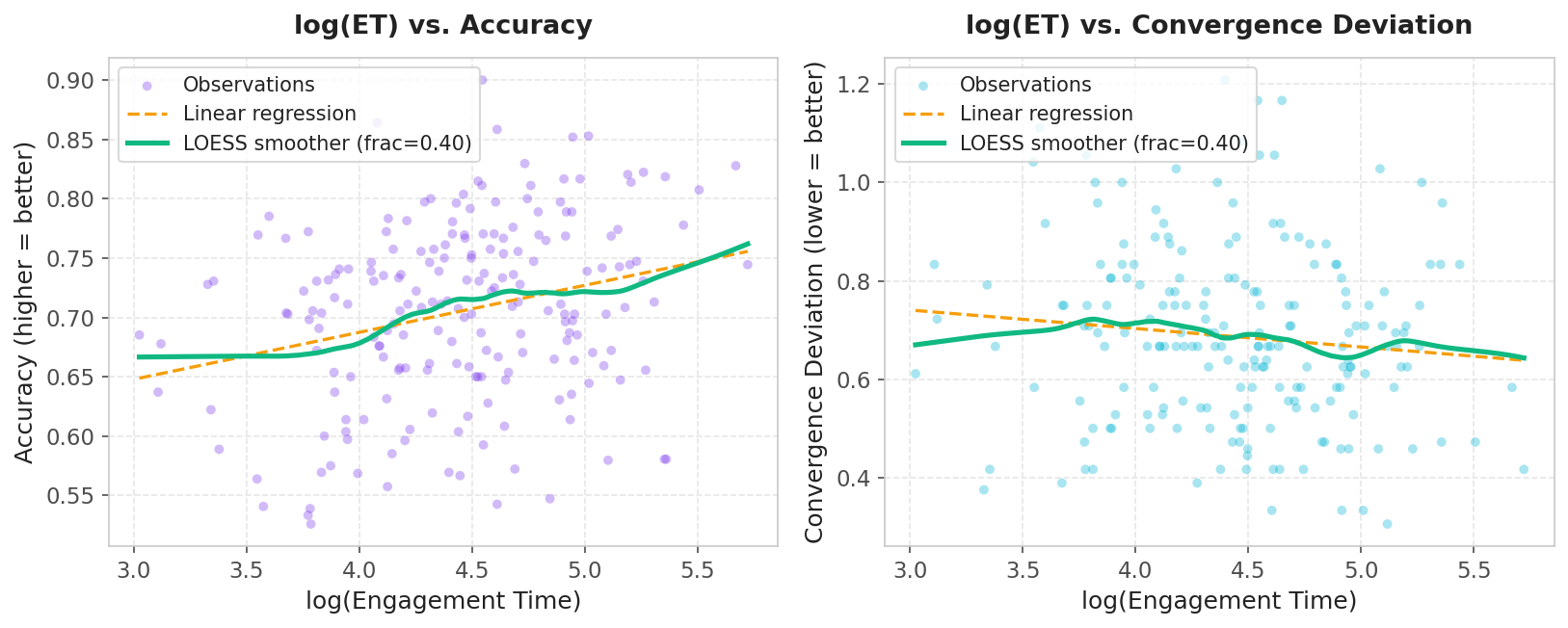}
    \caption{Relationship between log-transformed engagement time, $\log(\text{ET})$, and participant performance metrics: accuracy (left) and convergence deviation (right). Both linear regression (dashed orange) and LOESS smoothers ($\text{frac}=0.40$, solid green) indicate a positive association between engagement time and accuracy, alongside a slight reduction in convergence deviation.}
    \label{fig:ET}
\end{figure}

The distribution of participant engagement time during their interaction with the chatbot is heavily right-skewed (skewed towards longer durations), with most participants clustering around a median of 87.9 seconds, while a few highly engaged individuals extend up to a maximum of 305.4 seconds ($\approx$ 5 minutes). Because this right skewness violates standard linear modeling assumptions and creates extreme leverage points, a log-transformation ($\log(\text{Engagement Time})$) is applied to normalize the distribution and accurately capture the diminishing returns of additional chatting duration. This can be seen in Figure \ref{fig:ET}.

The correlation analysis using Spearman’s rank correlation ($\rho = 0.255$, p =  .0088) shows a highly statistically significant positive relationship between engagement time and rating accuracy, indicating that participants who spent more time chatting with the system made significantly more accurate ratings. Conversely, the relationship between engagement time and convergence is negative (Spearman’s $\rho = -0.115$, $p = .105$), indicating a minor trend where longer chatting times align participants slightly closer to the group consensus (lower deviation), though this effect does not reach statistical significance.

 Since the intervention phase of the experimental group consists in clicking questions instead of writing questions, we have not taken into account the engagement time of these arguments in the previous analysis. %
Observing the intervention also shows that there is a positive relation between the time people spend in this phase and accuracy (Spearman $\rho$ =  0.257, p = .0088). However, that's not the case for convergence (Spearman $\rho$ =  0.039, p = .6985).

\begin{figure}[]
    \centering
    \includegraphics[width=0.9\linewidth]{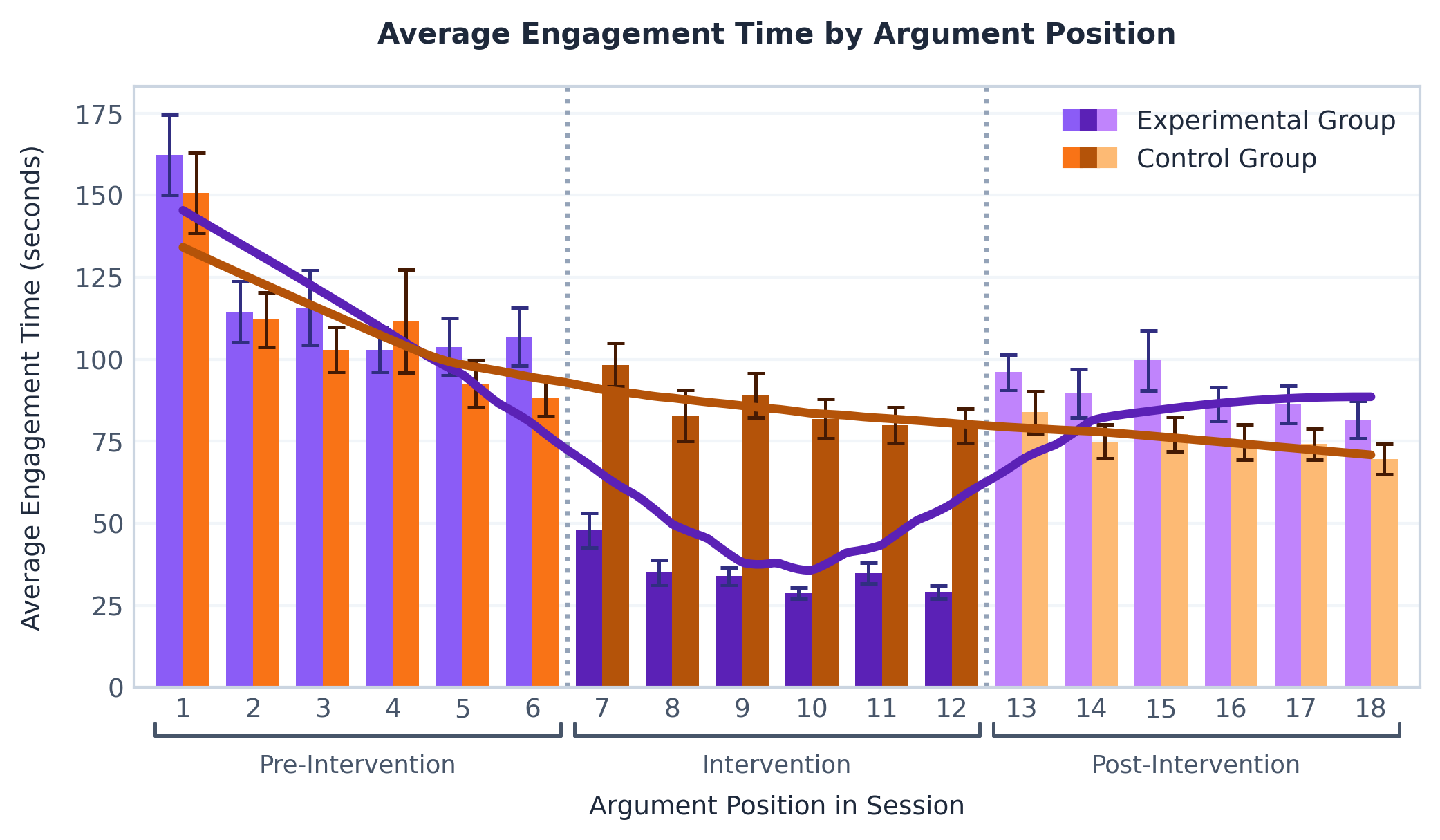}
    \caption{Comparison of average engagement time per argument position between Experimental and Control groups across Pre-Intervention, Intervention, and Post-Intervention phases. Error bars represent standard error, and solid lines indicate overall trends.}
    \label{fig:position}
\end{figure}

Finally, observing that both the experimental and the control group had a tendency to perform worse in the post-intervention phase, we hypothesized that participants might be getting tired by the time they reach the post-intervention. As seen in Figure \ref{fig:position}, in both groups participants keep investing less time as they advance in the experiment, which can be read as soft evidence for this hypothesis.

This analysis confirms that, while inevitable in this type of studies, the engagement of the participants had a direct impact on the results. Therefore, controlling for engagement time is very relevant.

\subsubsection{Argumentation Schemes and Questions Asked}
\label{sec:args}

While our questions were generated employing certain argumentation schemes, most of them contained more than one schematic structure. For this reason, it is not uncommon that, while some arguments have many questions directly related to their primary assigned scheme, in other cases, the questions are focused on other parts of the argument. 

\textit{Arguments from analogy} and \textit{Arguments from popular practice}  had very scheme-centered CQs, with the most frequently asked CQs questioning directly either the analogy or the relevance of the popular practice for the specific case: 

\begin{itemize}
    \item Analogy: "\textit{Are there differences between that household and Taylor's household?}" (asked in 41/103 trials for argument 10431)
    \item Analogy: "\textit{What tools, methods, and materials did Casey use? Could Alex do it better now?}" (asked in 67/103 trials for argument 4161)
    \item Popular Practice: "\textit{Are your parents' heating requirements similar to those of the newer homes using vents?}" (asked 39/98 trials for arguments 5231)
    \item Popular Practice: "\textit{Is Morgan going to use their computer differently than those classmates?}" (asked 34/98 trials for argument 9401)
\end{itemize}

In the other side of the distribution, we find \textit{Arguments from expert opinion} and \textit{Arguments from position to know}, in which the source (the central issue of both schemes) was rarely questioned: 

\begin{itemize}
    \item Expert Opinion: "\textit{Are the authors of those guidelines experts in nutrition or public health?}" (asked 1/98 trials for argument 15612)
    \item Expert Opinion: "\textit{What, exactly, do those guides state about vacuuming frequency and health? If the exact wording can't be checked, does the claim given appear incomplete or out of context?}" (asked 6/98 trials for argument 271201)
    \item Position to Know: "\textit{Who exactly did Casey talk to? What did Casey ask them?}" (asked 9/99 trials for argument 261181)
    \item Position to Know: "\textit{Do people who run cleaning services have a financial interest in recommending frequent visits?}" (asked 9/99 trials for argument 261181)
\end{itemize}

This observation does not imply that participants performed worst in these last examples, since most arguments contained many blind spots which did not have to be directly related to their primary argumentative structure. However, it does suggest which schemes were easier to observe by participants and which ones were more often overlooked.

\subsubsection{Participant Experience}
\label{sec:qualitative}

A final page collecting users feedback was placed at the end of the study. The two closed-answer questions about clarity of the instructions and helpfulness of the chatbot showed that 95.5\% of the participants found the instructions either clear or very clear, but only 84.1\% of the participants found the answers of the chatbot helpful or very helpful. 

The lower percentage of helpfulness indicated by some participants is to be expected, since the chatbot answers "\textit{I do not have that information}." 20.8\% of the times (in median) and "\textit{It is not clear if... \{content of the question\}}" also quite often. These answers correspond to the behavior we instructed the chatbot to have, since we made it very clear in our prompt that it could not make up any kind of information, and it should restrict to answering only the specific question the participant asked (see Appendix \ref{app:chatbot}). This was not a problem of design, since the absence of information can be a piece of evidence on its own (e.g. "\textit{It is not clear what is the source of Casey.}"), however, some participants interpreted this as a malfunction of the chatbot. This interpretation becomes quite clear in the open-ended feedback answer, where comments such as: 

\begin{itemize}
    \item \textit{"Oftentimes I would ask a reasonable question and be met with "I don't have that information." This should be seen as an answer, not an error, as it shows gaps in the chatbot's knowledge when making the argument."},
    \item or \textit{"fun trying to work out what questions to ask with such limited information."};
\end{itemize}

Coexisted with comments like: 

\begin{itemize}
    \item \textit{"The chatbot frequently did not know the answers or could not comment, so it was not always useful."},
    \item and \textit{"The chatbot was largely useless. If you're developing this for commercial use it needs a lot of work."}. 
\end{itemize}

If repeating this experiment in the future, it might be a good idea to include in the instructions that the chatbot not knowing some information is an expected behavior, since some participants seem to have missed this point and this could have affected their performance.

\section{Discussion}
\label{sec:discussion}

Overall, the findings suggest that critical questions can meaningfully support argument evaluation when they are provided to evaluators, while generating such questions independently remains more difficult. The following sections discuss these findings in relation to the hypotheses, the challenges of learning to formulate critical questions, and the implications for designing AI systems that support critical thinking.

\subsection{Suggested CQs improve argument evaluation}

Our results support H1: participants who received suggested CQs evaluated arguments significantly better across both metrics than they did at pre-intervention and compared to the control group. That said, our findings on convergence invite scrutiny: while the repeated-measures analysis of the within-subject design confirmed this effect, the simpler between-group comparison did not reach the same conclusion. Rather than viewing these tests as equivalent, we treat this difference as a limit on how strongly the effect can be claimed. Theoretically, this outcome reinforces Walton's \cite{walton_argumentation_2008} framework: presenting evaluators with the arguments' blind spots fosters deeper evaluation. Notably, this suggests that the intervention's benefit does not require evaluators to generate high-quality questions on their own, as simply receiving the prompts is sufficient to improve evaluation. Additionally, participants who received CQ suggestions were better able to identify certain weaknesses that were rarely identified in the independent questioning phase, showing that suggesting CQs to a person might give them a better understanding of the argument and its possible failures.

\subsection{Asking the right questions matters}

As shown in H2, participants also improved their rating when they managed to ask more questions with critical value on their own. However, the study also revealed the difficulties people face when trying to identify CQs unaided. A closer look at the questions generated by the participants points to a specific and recurring failure mode: participants tended to ask questions about the argument's conclusion rather than about the inferential link connecting premises to conclusion. For instance, in the argument concerning a laptop's battery life, several participants asked about the computer's graphics performance because they were trying to decide the best course of action (which computer to buy), but not challenging the actual argument being presented, which was about battery needs. 

In the context of everyday, low-stakes arguments, this might look like a minor slip. But the same failure mode could have more troubling consequences when applied to other arguments, such as those trying to justify prejudice. Consider a politician stating: "\textit{People are angry because the economy is struggling. This particular ethnic group has grown rapidly during the same period. Therefore, they are responsible for our economic problems}". Questions like "\textit{How much money do they receive in government benefits? How much would the country save by excluding them?}" have the surface form of scrutiny, but do not challenge the argument's actual weak point: that no evidence has been offered that this group's growth is causally responsible for the economic problems described. A genuinely critical question would instead ask what evidence supports that causal claim. Because the ineffective question still looks like critical engagement, this pattern is arguably more dangerous than not asking a question at all: it can create a false sense of having scrutinized the argument while leaving its actual weakness untouched. This risk reinforces the need for approaches that specifically help people distinguish questions that challenge an argument's reasoning from questions that merely probe its conclusion. 

\subsection{Supporting reasoning with CQs is not the same as teaching it}

We did not observe an improvement in participants' ability to generate CQs after the intervention (H3), nor did we observe an improvement in rating (H4).  In this work, we conjectured that the diminishing time people spent in each argument could be read as a sign of fatigue, which could explain why performance tends to degrade over time. However, understanding the difficulty of learning how to ask CQs would require an entirely new study. Several non-exclusive explanations are plausible: the intervention may have been too brief to produce a measurable learning effect, the associated activity may not have demanded enough sustained attention to support internalization, or recognizing CQ patterns may simply be a difficult skill to acquire in a single session regardless of exposure. We cannot distinguish between these explanations with the current design, but they point towards different directions for follow-up work. 

An exploratory subgroup analysis did show a small improvement among participants with a university degree. This raises the possibility that the capacity to recognize CQ patterns is not evenly distributed across participants, and that prior educational background may play a moderating role. We are cautious about over-interpreting this result given its exploratory status, and explaining why higher education would be associated with this specific skill would require drawing on the pedagogy and education literature more directly than the current study does.

\subsection{Implications of designing AI to support Critical Thinking}

Argument evaluation has been identified as one of the central skills of CT. Taken together, the results demonstrated the value of critical questions in supporting argument assessment, and the challenges individuals face in formulating these questions independently highlight the need for supportive mechanisms. Reflecting this need, researchers have proposed AI-driven tools that prompt users with CQs \cite{calvo-figueras-agerri-2024-critical}. Such technologies offer a promising means of fostering reasoned discussion, enhancing the detection of fallacies, and strengthening resilience to misinformation \cite{musi_developing_2023}.

Despite its potential, the automated generation of critical questions faces several challenges. Generative models often struggle with deep counter-reasoning, producing generic or superficial questions rather than identifying hidden assumptions, missing evidence, or logical weaknesses \cite{calvo-figueras-agerri-2024-critical}. This leads to redundant candidates and the need for complex reranking pipelines \cite{kanadan2025can}. Progress is further limited by the lack of expert-annotated argumentation corpora and evaluation metrics that capture semantic validity, relevance, and dialectical effectiveness \cite{calvo-figueras-etal-2025-overview}. The results of this study motivate further research in this direction to fill the current gaps. %

\section{Limitations and Future Work}
\label{sec:future}

While previous work has proposed using LLMs for prompting users with CQs to enhance their critical thinking and encourage deeper reflection \cite{calvo-figueras-agerri-2024-critical}, we do not use fully LLM-generated CQs in this experiment. Instead, we use a manually curated version of CQs generated by LLMs combined with questions from the argumentation schemes theory. Since previous work has shown that current of-the-shelf LLMs are not very successful at asking these questions \cite{calvo-figueras-agerri-2025-benchmarking}, using an LLM without supervision would have introduced noise from bad questions in our experiment, which might have prevented us from isolating the effects of being prompted with good CQs. %
Nonetheless, the results of this study support the need for research on training better systems to generate CQs automatically. 

During the experiment, an LLM is indeed used to answer people's questions, which is convenient given the online and open-ended design of the task. As we have reported, using an LLM to answer questions did cause some issues in the answers, such as the LLM answering with more information than it was requested to. In addition, LLMs are used throughout the study to generate and evaluate the data, always under strict human supervision. Both LLM's and author's biases might have been introduced when generating the materials. To mitigate potential sources of bias, we incorporated multiple safeguards, including the use of multiple independent annotators and real-world data as the basis for the synthetic data generation process. Furthermore, all LLM-generated outputs were subject to strict quality control and validation procedures. 

Finally, we have studied CQs as individual questions. However, participants might have used them as a collection of evidence. Therefore, a question that might not be critical on its own, can become critical in combination with other pieces of information. However, this analysis would have required a completely different evaluation approach. Since we make the data public, we open the door to this work being completed in the future. 

This study points towards three research directions. First, on the technical side, on how to develop automated systems that can generate adequate critical questions. Second, on the pedagogical direction, regarding how to use these systems to promote more reason-based discussions, hopefully providing users with higher skepticism towards fallacies and disinformation. And third, regarding long-term impact, on the potential of these systems for teaching how to ask CQs independently, inoculating people long-term against weak arguments. While our experiment did not show such effects for all participants, the short span of the intervention, the tiredness of the participants, or the passive design of the intervention might have played a role in this output. Therefore, we can not discard these effects, specially not for higher-educated users.

Repeating this study using controversial arguments and keeping track of participants initial stances could be an interesting path for the future. However, using controversial arguments requires a very meticulous methodology for choosing topics and arguments, as it becomes easier to embed the authors' own biases when making these choices. 

Finally, although characters were given gender-neutral names to avoid gender bias in the study materials, participants frequently assigned them binary pronouns. While we found no relationship between pronoun use and argument ratings, pronouns appeared in 35.3\% of arguments (1,060/3,000), with notable differences by participant gender: 32 female participants predominantly assumed male characters, compared to only half as many who predominantly assumed female characters, while male participants rarely predominantly assumed female characters.  These patterns suggest that the resulting dataset could support future research on gender bias.

\section{Conclusion}
\label{sec:conclusion}

This study examined whether critical questions support the critical evaluation of argument strength. Suggesting CQs to participants improved the accuracy of their ratings and reduced the distance between participants' ratings, indicating convergence toward more consistent judgments. A higher proportion of self-generated critical questions was also associated with better ratings. By contrast, the ability to generate critical questions independently proved difficult to acquire. The intervention tested in this study did not improve this ability for most participants, suggesting that critical questioning is not readily learned through brief exposure. The results were reinforced by two further observations: participants tended to select suggested CQs they would rarely have produced themselves; and participants often failed to recognize which questions carried genuine critical value. Taken together, these findings suggest that systems that highlight critical questions can meaningfully support users' evaluation of arguments. Whether this kind of systems can also build durable, independent critical-questioning skills remains an open question.

\begin{acks}

 THESE ARE THE ACKNOLEDGEMENTS
 
\end{acks}

\bibliographystyle{ACM-Reference-Format}
\bibliography{Argument-disinformation,clara,others}

\appendix

\setcounter{figure}{0}
\setcounter{table}{0}
\renewcommand{\thefigure}{A\arabic{figure}} 
\renewcommand{\thetable}{A\arabic{table}}

\renewcommand{\shortauthors}{Calvo Figueras et al.}

\section{Study Design}
\label{app:study}

\subsection{Demographic Questions}

\begin{figure}[H]
  \centering
  \includegraphics[width=\linewidth]{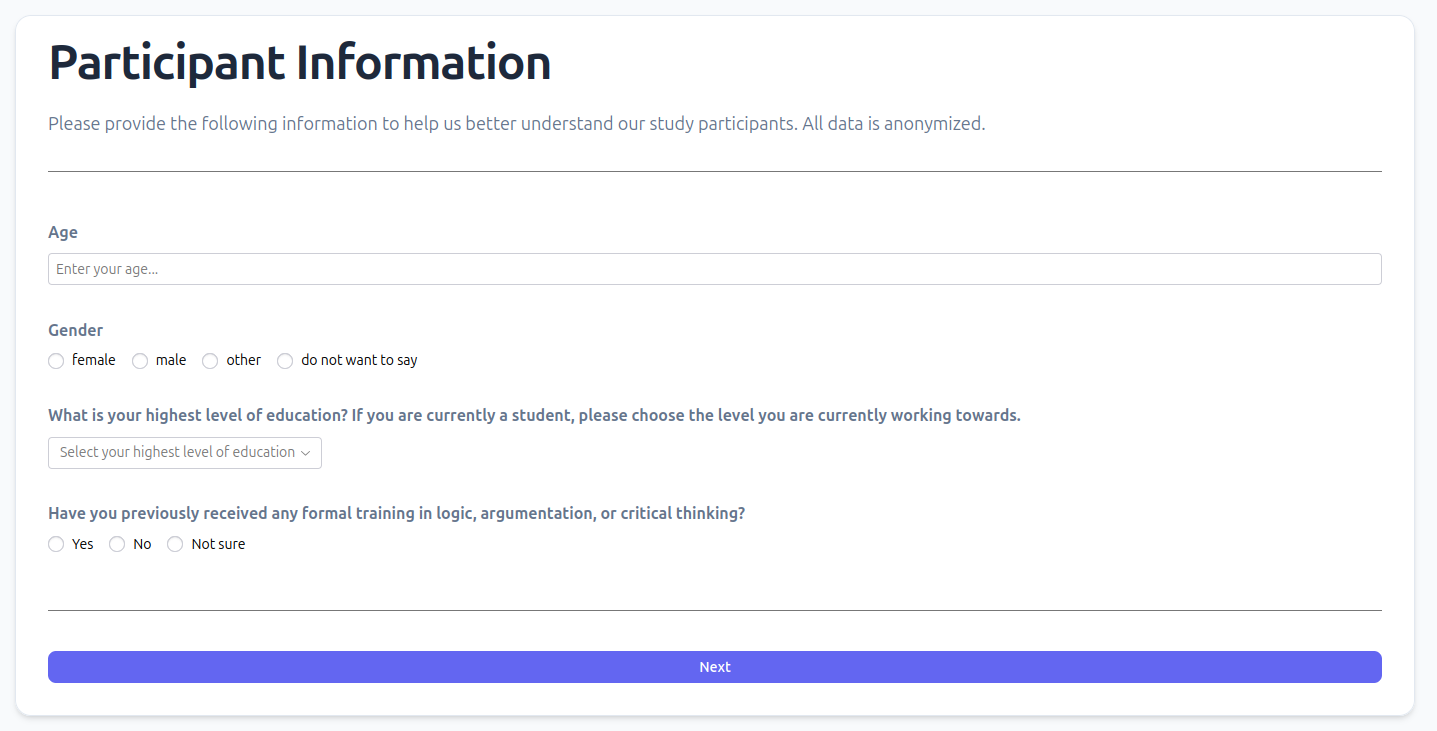}
  \caption{Demographic questions, asked between the initial instructions and the tutorial.}
  \Description{Demographic Questions}
  \label{fig:demo}
\end{figure}

\subsection{Instructions}
\label{app:instructions}

\begin{figure}[h]
  \centering
  \includegraphics[width=\linewidth]{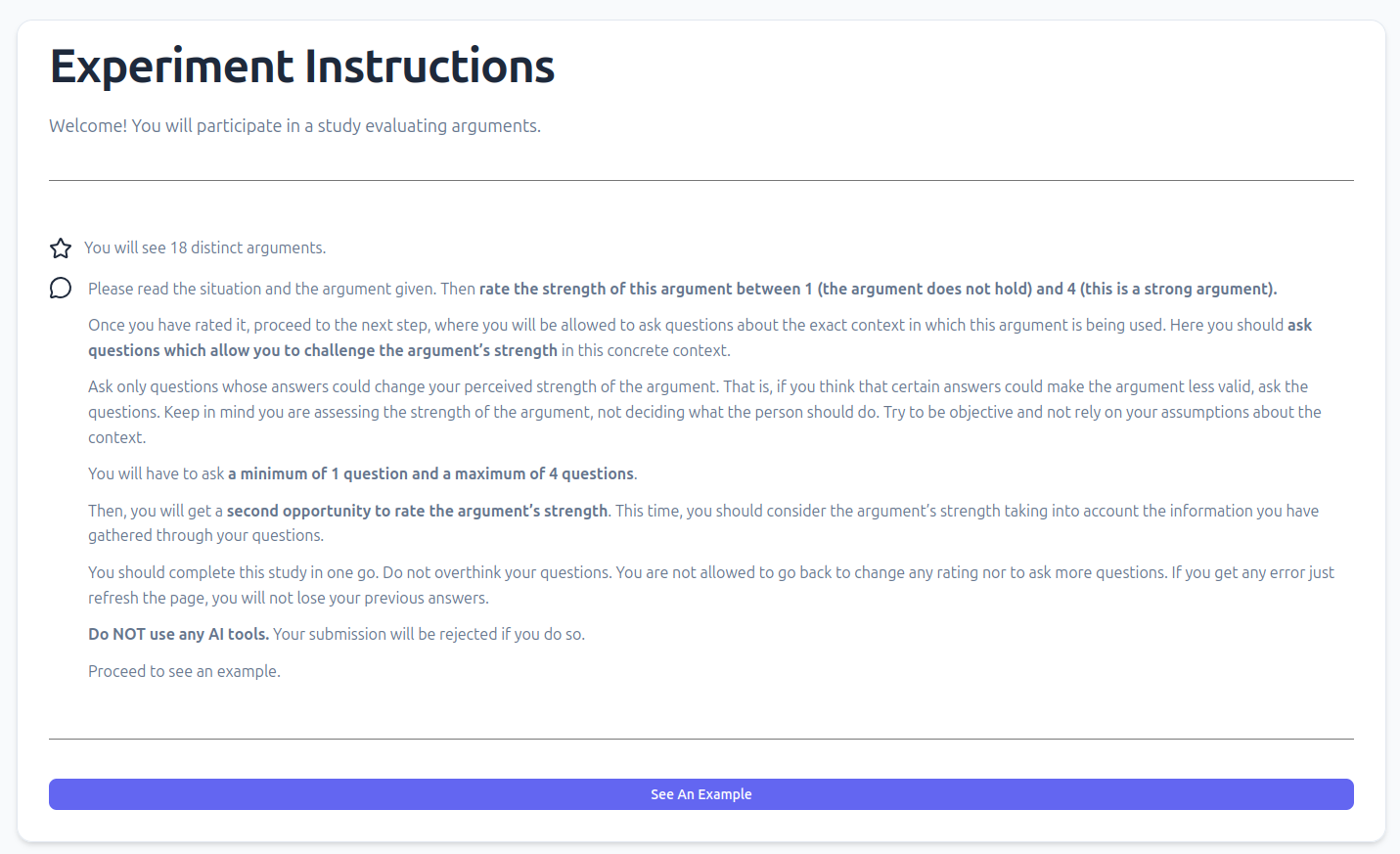}
  \caption{Initial instructions given to the participants.}
  \Description{Initial instructions}
  \label{fig:ins1}
\end{figure}

\begin{figure}[t]
  \centering
  \includegraphics[width=\linewidth]{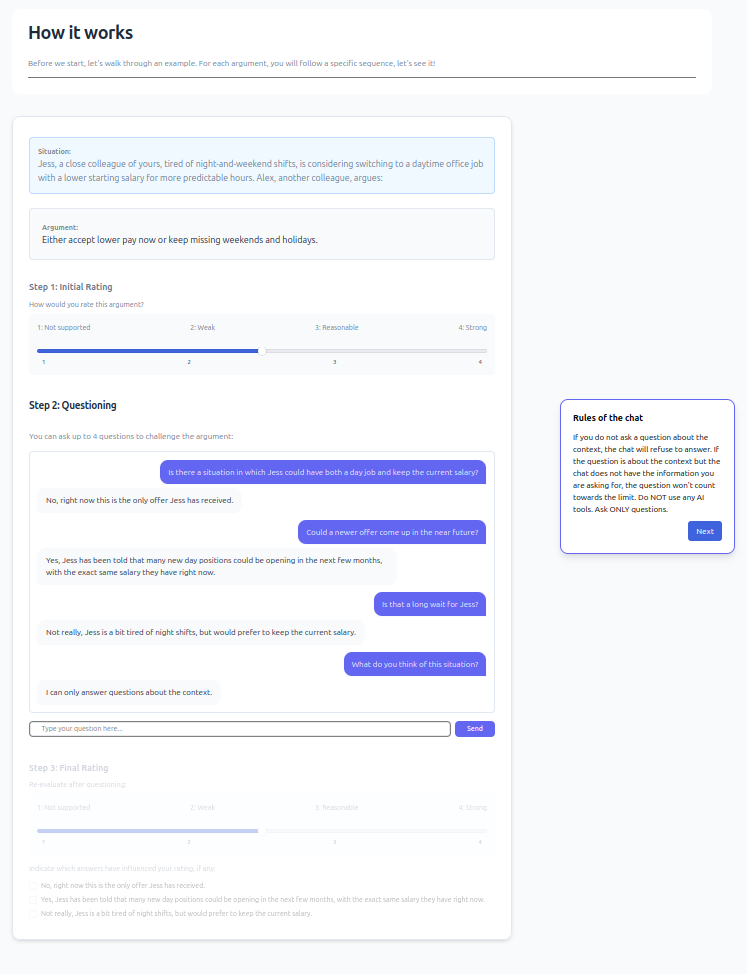}
  \caption{Step-by-step tutorial.}
  \Description{Instructions}
  \label{fig:ins2}
\end{figure}

\subsection{Final Questions}

\begin{figure}[H]
  \centering
  \includegraphics[width=\linewidth]{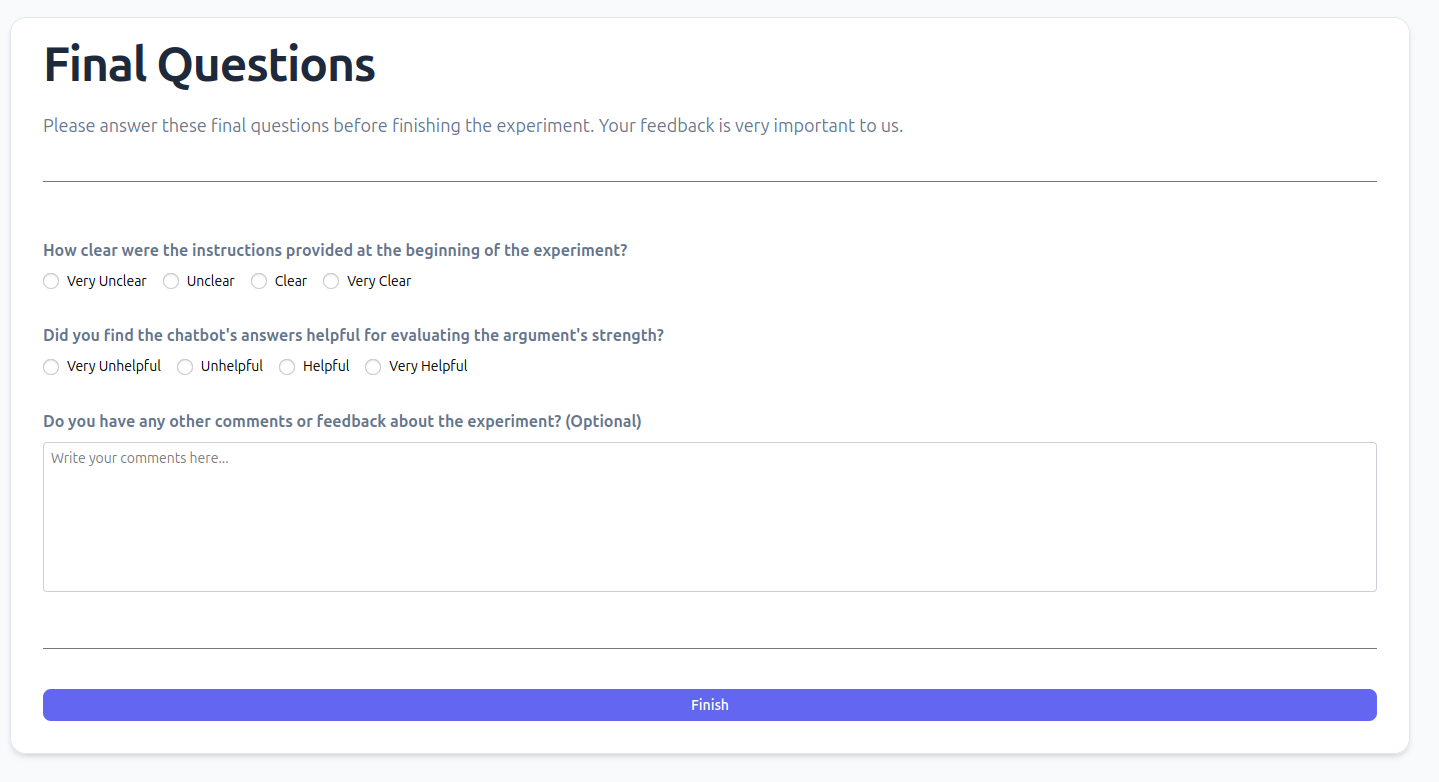}
  \caption{Final Questions, asked at the end of the experiment.}
  \Description{Final questions}
  \label{fig:final}
\end{figure}

\subsection{Argument Assessment}
\label{sec:interface}

\begin{figure}[H]
  \centering
  \includegraphics[width=\linewidth]{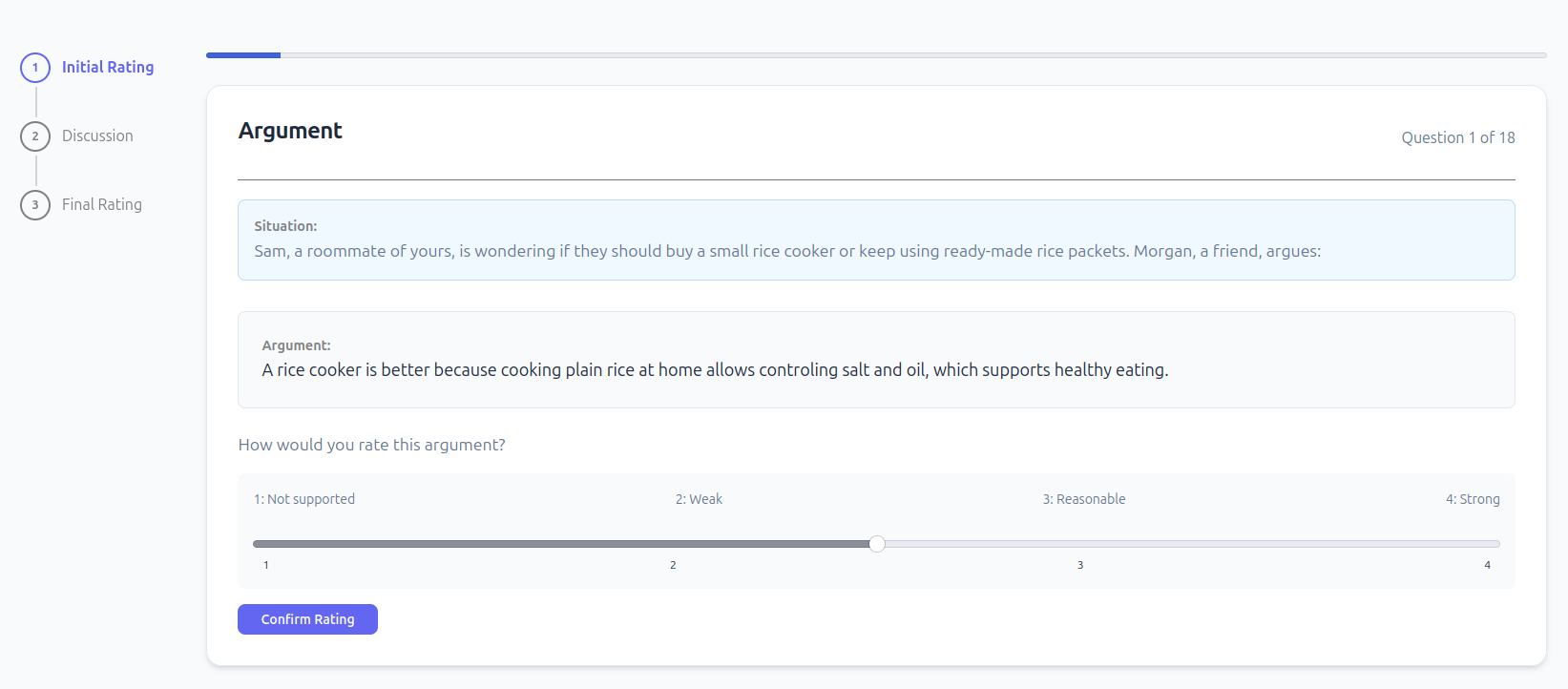}
  \caption{Step 1: Initial Rating}
  \Description{Step 1: Initial Rating}
  \label{fig:stp1}
\end{figure}

\begin{figure}[H]
  \centering
  \includegraphics[width=\linewidth]{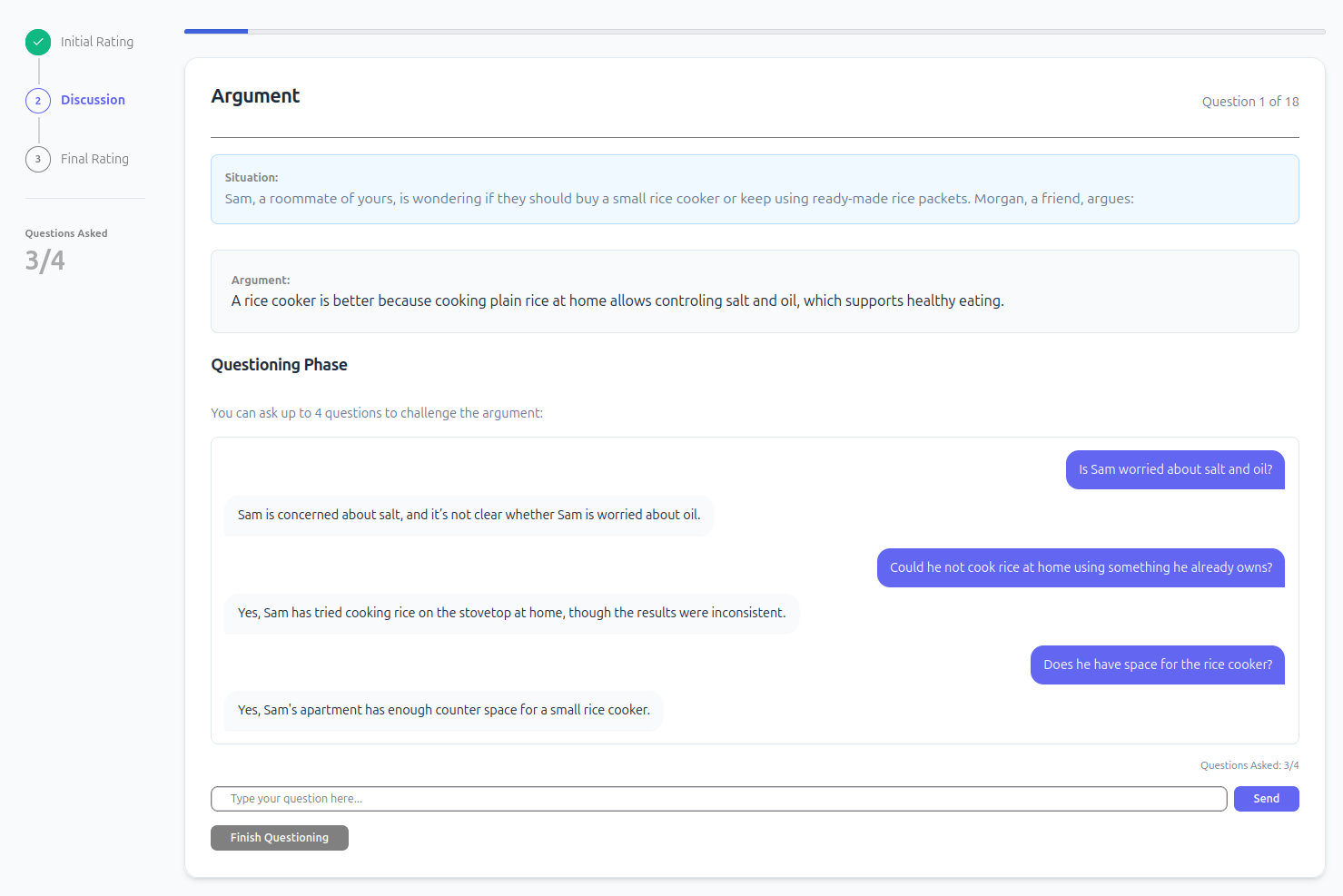}
  \caption{Step 2: Questioning Step}
  \Description{Step 2: Questioning Step}
  \label{fig:stp2}
\end{figure}

\begin{figure}[H]
  \centering
  \includegraphics[width=\linewidth]{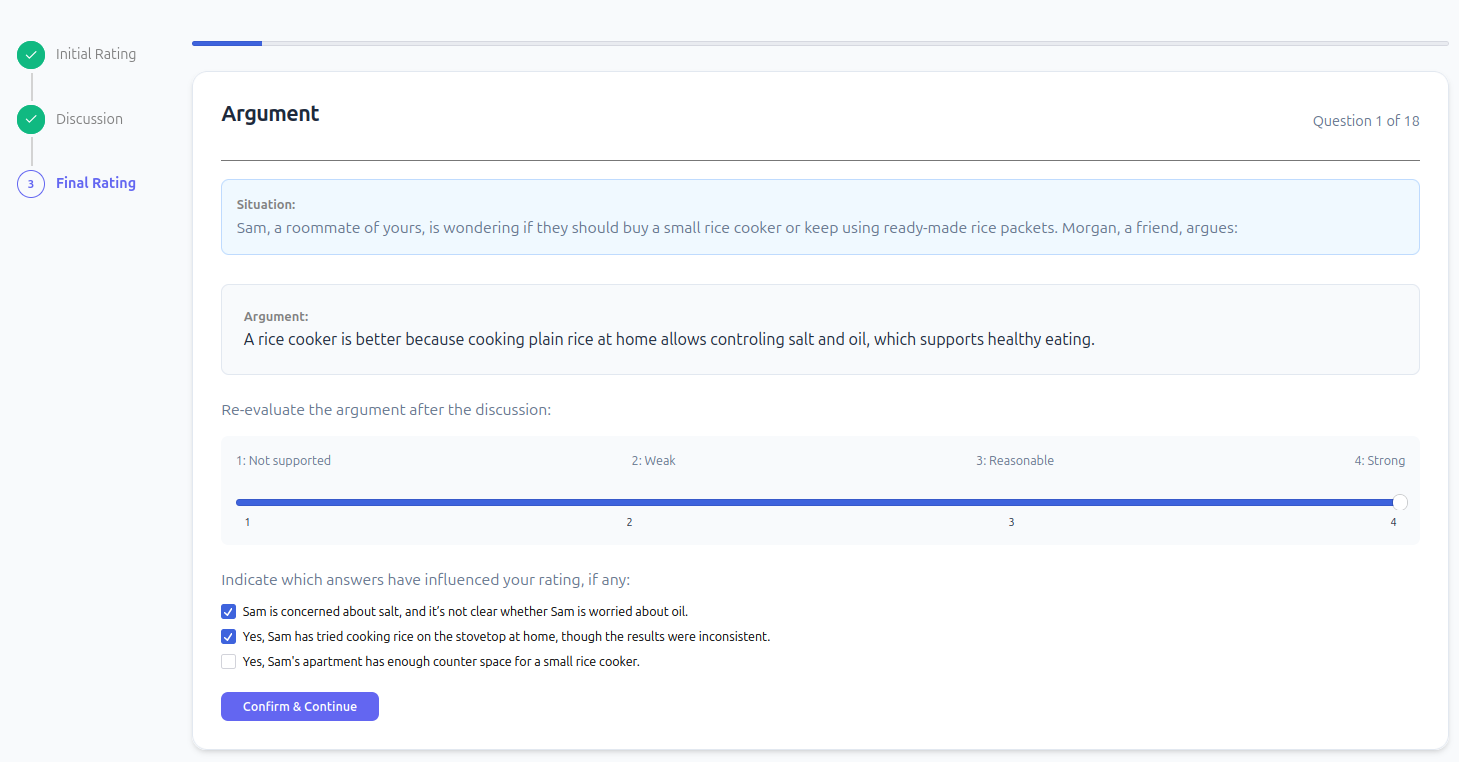}
  \caption{Step 3: Second Rating}
  \Description{Step 3: Second Rating}
  \label{fig:stp3}
\end{figure}

\clearpage

\section{Experiment Material}

\subsection{Practical Decision Regex}
\label{app:regex_dec}

This regex was designed to extract the Reddit posts that seemed to be talking about practical decisions.

\begin{footnotesize}
    
\begin{verbatim}
DECISION_PATTERNS = [
        r"should i .* or .*",
        r"\bvs\.?\b",
        r"which .* better",
        r"new or used",
        r"choose between",
        r"recommend .* between",
        r"a or b",
    ]
\end{verbatim}
\end{footnotesize}

\subsection{Practical Advice Regex}
\label{app:regex_adv}

This regex was designed to extract the Reddit comments that seemed to be giving practical advice. 

\begin{footnotesize}
    
\begin{verbatim}
CONTEXT_MARKERS = [
        "if ",
        "when ",
        "depends on",
        "as long as",
        "in your case",
        "given that",
        "because",
        "unless",
    ]
\end{verbatim}
\end{footnotesize}

\clearpage

\subsection{Situations and Arguments Generation}
\label{app:situation_prompt}

To generate the situations and arguments from the collected Reddit posts, we used GPT 5.4\footnote{Version gpt-5\_4-2026-03-05. Accessed through the API endpoint with default parameters. } with the instructions provided in Figure \ref{fig:zero-shot_prompt}. To transform the situations and facilitate the interaction of the participants, we used the instructions in Figure \ref{fig:situation_transform}. 

\begin{figure}[h]
\begin{minipage}[b]{1\textwidth}
  \centering \scriptsize
  \begin{tcolorbox}[boxrule=1pt,colback=white,colframe=mycustomcolor]

Take the 10 situations exposed bellow, read them, and generate two or three simplified situations of the kind of issues that people ask about. Do not use personal names, brand names or product names.

For instance, in a story like "Should I buy a Nexus 2000 or a MacBook Air?", just say "I am considering if buying computer A or B. Which one should I buy?".

Basically, I want this to look like synthetic examples of debates for a school textbook.

I want you to generate the following information.

PROBLEM: Here you should expose the simplified question (e.j. "Should I buy a new or a used car?", "Should I use sunglasses on a cloudy day?")

ARGUMENTS: Write up to 5 arguments that people has given or could be given. Write them in a way that fits one of these argumentation schemes:

- Argument from Sign

- Argument from Example

- Argument from Verbal Classification

- Argument from Position to Know

- Argument from Expert Opinion

- Argument from Cause to Effect

- Argument from Consequences

- Argument from Analogy

- Argument from Popular Opinion

- Argument from Popular Practice

- Argument from Bias

- Generic Ad Hominem

- Practical Reasoning

- Argument from Alternatives

- Argument from Danger Appeal

- Argument from Values

- Argument from Fear Appeal

- Circumstantial Ad Hominem

Remember:

- Do not use brand or product names, but rather "I am considering computer A or B", "B has the advantage of being very fast".

- Simplify the problem and the vocabulary: do not use technical terms that can not be understood by an average person.

- Use the references to get ideas, but create a fictional situations and arguments.
- Make the situations as different from each other as possible.

- The topics of discussion should be as domestic as possible. The best topics are the ones that most people could encounter.

- Specify what are we talking about. Right: "Should I buy a manual or a robot vacuum?" Wrong: "Should I choose mechanical or electric products?". The second one is wrong because it does not specify an actual product.

- Make the arguments short, do not give many arguments in one.

- Indicate which argumentation scheme you are using.

Example situations: \{reddit\_publications\}

  \end{tcolorbox}
  \vspace{-1em}
  \caption{Prompt for creating the situations and arguments based on the Reddit publications. }
  \Description{Prompt for creating the situations and arguments based on the Reddit publications. }
  \label{fig:zero-shot_prompt}
\end{minipage}
\end{figure}

\begin{figure}[h]
\begin{minipage}[b]{1\textwidth}
  \centering \scriptsize
  \begin{tcolorbox}[boxrule=1pt,colback=white,colframe=mycustomcolor]

Rewrite the following question by giving it a bit of context of who is asking them. Also introduce another person who going to give an argument. 

For example, for the question: "Should I switch from a night-and-weekend job to a daytime office job with lower starting pay?"
Generate something like: "A good friend of yours is wondering if they should switch from a night-and-weekend job to a daytime office job with lower starting pay? Another friend argues:"

Use generic characters which are not gendered. For instance: friend, parent, cousin, sibling, neighbour, colleague, etc. 

Here is the question: \{question\}

  \end{tcolorbox}
  \vspace{-1em}
  \caption{Prompt for adapting the situations to the experiment format. }
  \Description{Prompt for adapting the situations to the experiment format. }
  \label{fig:situation_transform}
\end{minipage}
\end{figure}

\clearpage

\subsection{Distribution of the Generated Arguments}
\label{app:arg_distribution}

We chose the set of argumentation schemes based on those included in \cite{calvo-figueras-agerri-2024-critical}, since these were found to be common schemes in naturally-occurring text. However, some schemes were never used by the model (first column of Table \ref{tab:arg_distribution}), and some schemes were never used right, resulting in only 88 usable arguments. 

\begin{table}[H]
\small
\centering

\begin{tabular}{l |c| c}
\toprule
\textbf{Argumentation Scheme} & \textbf{Generated} & \textbf{After Filtering} \\
\midrule
\small
Practical Reasoning & 33 & 16 \\
Argument from Consequences & 27 & 10 \\
Argument from Analogy & 15 & 8 \\
Argument from Popular Practice & 17 & 6 \\
Argument from Values & 15 & 3 \\
Argument from Expert Opinion & 16 & 12 \\
Argument from Danger Appeal & 13 & 8 \\
Argument from Sign & 5 & 2 \\
Argument from Example & 19 & 10 \\
Argument from Position to Know & 9 & 5 \\
Argument from Alternatives & 26 & 2 \\
Argument from Bias & 2 & 1 \\
Argument from Popular Opinion & 5 & 4 \\
Argument from Fear Appeal & 1 & 1 \\
Argument from Cause to Effect & 1 & 0 \\
Argument form Verbal Classification & 0 & 0 \\
Generic Ad Hominem & 0 & 0 \\
Circumstantial Ad Hominem & 0 & 0 \\
\midrule
\bf TOTAL & \bf 204 & \bf 88 \\
\bottomrule
\end{tabular}
\caption{Distribution of the generated arguments and the final arguments after filtering them manually. }
\Description{Distribution of the generated arguments and the final arguments after filtering them manually. }
\label{tab:arg_distribution}
\end{table}

\subsection{Critical Questions Generation}
\label{app:cq_generation}

The critical questions were generated using state-of-the-art models, following its known performance in the task in descending order\footnote{See the Critical Questions Generation Leaderboard in \cite{calvo-figueras-agerri-2025-benchmarking}: \url{https://huggingface.co/spaces/HiTZ/Critical_Questions_Leaderboard}.} The models used were: \textit{claude-sonnet-4-6, gpt-4o-2024-08-06, Meta-Llama-3-70B, and google\_gemma-2-27b-it}. For all models, we used the prompt in Figure \ref{fig:cqs_generation} and their default parameters in HuggingFace or API endpoints.

\begin{figure}[h]
\begin{minipage}[b]{1\textwidth}
  \centering \scriptsize
  \begin{tcolorbox}[boxrule=1pt,colback=white,colframe=mycustomcolor]

Suggest 5 critical questions that should be raised before accepting the argument in this text:
                
Text: \{context\} "\{argument\}"
                
Give one question per line. Make the questions simple, and do not give any explanation regarding why the question is relevant.

  \end{tcolorbox}
  \vspace{-1em}
  \caption{Prompt for generating the critical questions. }
  \Description{Prompt for generating the critical questions. }
  \label{fig:cqs_generation}
\end{minipage}
\end{figure}

\clearpage

\subsection{Context Generation}
\label{app:context_generation}

The full contexts were generated using the model Claude Opus 4.5 with a set maximum tokens of 400 through the API endpoint. First, each critical question was answered sequentially using the prompt in Figure \ref{fig:context_generation} and keeping track of the previously answered questions. Then, the neutral context was generated using the prompt in Figure \ref{fig:neutral_context} and taking into account all the previous information. 

\begin{figure}[H]
\begin{minipage}[b]{1\textwidth}
  \centering \scriptsize
  \begin{tcolorbox}[boxrule=1pt,colback=white,colframe=mycustomcolor]

You are an expert in argumentation theory and context design for behavioral experiments.

Situation: \{situation\}

Argument: "\{argument\}"

Critical question: "\{cq\}"

\{previous\_context\}

Your task: \{RESPONSE\_TYPE\_PROMPTS[response\_type]\}

Rules:

1. Write one or two short, plain factual sentences. No literary language.

2. The fact must be directly relevant to the critical question.

3. Do not mention the argument label or explain why you are writing this fact.

4. COHERENCE IS MANDATORY: Before writing your response, check every established fact above. Your response must not contradict any of them, even indirectly or implicitly. 
   For example, if a previous fact states that a character lives alone, do not write 
   anything that implies they live with others. If a previous fact establishes a 
   character's profession, do not write anything inconsistent with that profession.
   
5. Do not introduce proper names not mentioned in the situation. Use relational terms 
   (e.g. "a colleague", "a relative").
   
6. Do not use acronyms without defining them.

7. Write as a factual statement about the situation, not as a direct answer 
   to the question. However, the fact you write must address the specific 
   subject of the critical question. Do not write facts that are only 
   tangentially related to the question.

  \end{tcolorbox}
  \vspace{-1em}
  \caption{Prompt for generating the full context sequentially. }
  \Description{Prompt for generating the full context sequentially. }
  \label{fig:context_generation}
\end{minipage}
\end{figure}

\begin{figure}[H]
\begin{minipage}[b]{1\textwidth}
  \centering \scriptsize
  \begin{tcolorbox}[boxrule=1pt,colback=white,colframe=mycustomcolor]

You are an expert in context design for behavioral experiments.

Situation: \{situation\}

Argument: "{argument}"

Facts already established in this context:
\{facts\_summary\}

Your task: Write a short paragraph of neutral background information about the situation and characters. This paragraph should:

- Add realism and color to the situation

- Explain the main details of the situation someone could wonder about

- Be consistent with the established facts

- Contain NO information that could help evaluate the argument

- Use plain, direct language

- Not introduce proper names not present in the situation

- Maximum 300 words

  \end{tcolorbox}
  \vspace{-1em}
  \caption{Prompt for generating the neutral context.  }
  \Description{Prompt for generating the neutral context.  }
  \label{fig:neutral_context}
\end{minipage}
\end{figure}

\clearpage

\section{Study Arguments}
\label{app:args}

\begin{footnotesize}
\begin{longtable}{|p{0.8cm}|p{1.2cm}|p{1.2cm}|p{3.5cm}|p{2.5cm}|p{1.1cm}|c|c|}
\hline
\makecell[c]{\textbf{ID}} & \makecell[l]{\textbf{Topic}} & \makecell[l]{\textbf{Scheme}} & \makecell[l]{\textbf{Situation}} & \makecell[l]{\textbf{Argument}} & \makecell[l]{\textbf{Assigned} \\ \textbf{Label}} & \makecell[c]{\textbf{Expert} \\ \textbf{Rating}} & \makecell[c]{\textbf{Set}} \\
\hline
\endhead
\hline
\endfoot
\hline
\endlastfoot
141 & Food & Argument from Values & Sam, a roommate of yours, is wondering if they should buy a small rice cooker or keep using ready-made rice packets. Morgan, a friend, argues: & A rice cooker is better because cooking plain rice at home allows controling salt and oil, which supports healthy eating.  & reasonable & 3.7 & 1 \\
\hline
272 & Clothes & Argument from Popular Practice & Kay, a friend of yours, is packing for an upcoming trip and is wondering whether to use compression cubes or just stuff clothes loosely in their suitcase. Noa, another friend of yours, argues: & Many frequent travelers skip cubes and just stuff clothes into a liner bag. & reasonable & 3.0 & 1 \\
\hline
5212 & Business & Argument from Analogy & Riley, a friend of yours, is about to launch an online workshop and is wondering if they should start with a free trial or charge a small fee from day one. Jordan, another friend, argues: & A mentor who has launched similar workshops says starting free helps gather early users quickly. & not supported & 1.2 & 1 \\
\hline
11432 & Education & Practical Reasoning & Jay, a close friend of yours, is learning Korean and wonders: when watching shows in Korean, should they use subtitles in Korean or watch without subtitles? Noa, another friend, argues: & Subtitles help learning spelling and noticing grammar patterns that could be missed by ear. & reasonable & 3.2 & 1 \\
\hline
11481 & Food & Argument from Popular Practice & Alex, a neighbour of yours, is upgrading their kitchen and is wondering if they should choose an electric pepper grinder or a manual pepper grinder. Riley, another neighbour, argues: & Many home cooks still use manual grinders, suggesting they hold up well.  & weak & 2.0 & 1 \\
\hline
251141 & Finance & Practical Reasoning & Sky, your partner, is wondering whether to buy a new or a used car. Taylor, a friend of yours, argues: & If you buy used, you might pay cash and avoid taking a loan.  & weak & 1.0 & 1 \\
\hline
3111 & Finance & Argument from Consequences & Taylor, your cousin, just moved to a new city and is trying to budget, and is debating whether to rent a small studio and live alone or to live with roommates to save more. Sky, a friend of Taylor's, argues: & A studio costs more each month, which slows building an emergency fund and other goals.  & not supported & 1.0 & 2 \\
\hline
6251 & House & Argument from Analogy & Alex, a neighbour, is renovating their hallway and is wondering whether to lay plank flooring along the hallway or across it. Charlie, another neighbour, argues: & Like stripes on clothes, planks running along the hall make it look longer.  & strong & 3.3 & 2 \\
\hline
12531 & House & Argument from Danger Appeal & Charlie, a parent of yours, is wondering whether to build a wooden bed frame or buy a ready-made one. Ren, your sibling, argues: & If it's built poorly, the bed could wobble or even collapse.  & strong & 3.2 & 2 \\
\hline
15612 & Food & Argument from Expert Opinion & Jordan, a neighbour of yours, is wondering if they should choose whole-grain pasta or regular pasta for their meals. Casey, another neighbour, argues: & Many guidelines recommend making about half your grains whole for better overall health. & weak & 1.8 & 2 \\
\hline
271201 & Technology & Argument from Expert Opinion & Robin, a colleague, is wondering if they should buy a robot vacuum or a manual vacuum. Sam, another colleague, argues: & Health guides say frequent vacuuming reduces dust, and robots make daily cleaning more likely.  & reasonable & 3.5 & 2 \\
\hline
291281 & Life-style & Argument from Values & Charlie, a teammate of yours, is wondering if they should adopt a pet now or wait until their schedule is lighter. Jordan, another teammate, argues: & Adopting gives a homeless animal a stable home, which is good. & not supported & 1.2 & 2 \\
\hline
271 & House & Practical Reasoning & Riley, a neighbour who recently moved into an older home, is wondering if they should replace a decades-old but still working refrigerator to save on electricity. Sky, your partner, argues: & Cleaning coils, and checking door seals can cut energy use without buying a new refrigerator. & not supported & 1.5 & 3 \\
\hline
6232 & Business & Practical Reasoning & Jay, who recently started a candle-making side business, is wondering if they should sell their handmade candles on big marketplaces or only on their own online shop. Jordan, another friend, argues: & Running your own shop lets you build a customer list and control your brand. & reasonable & 3.7 & 3 \\
\hline
17712 & Job & Argument from Consequences & Jay, a friend of yours, recently applied to several jobs and is wondering whether to keep waiting for replies or send follow-up emails now. Taylor, another friend, argues: & If you follow up too soon, you may annoy the employer.  & reasonable & 3.8 & 3 \\
\hline
20881 & Technology & Argument from Consequences & Morgan, a good friend of yours, is wondering if they should choose a steady system or a fast-changing system for their family laptop. Sky, another friend, argues: & The fast‑changing system may break a printer or app after big updates. & weak & 1.8 & 3 \\
\hline
21882 & Sport & Argument from Cause To Effect & Jay, a good friend of yours, is wondering if they should plan their workout the day before or decide at the last minute. Sky, another friend, argues: & Deciding at the last minute means small hassles, such as a cold, chores, or phone distraction can derail the workout. & weak & 2.7 & 3 \\
\hline
261181 & House & Argument from Position to Know & Jordan, a relative of yours, is wondering if they should hire a house cleaner or do all the cleaning themselves. Casey, another relative, argues: & People who run cleaning services say short, frequent visits are more efficient than rare deep cleans.  & strong & 1.7 & 3 \\
\hline
4161 & House & Argument from Analogy & Alex, your neighbour, is wondering if they should glue the torn shower door strip or replace it. Casey, a friend, argues: & I tried glue on a similar strip before; it held for a month and then failed. & weak & 2.0 & 4 \\
\hline
7291 & Technology & Practical Reasoning & Avery, a classmate of yours, is wondering if they should buy laptop A with long battery life or laptop B with stronger graphics. Morgan, another classmate, argues: & For a full day of classes without charging, choosing the long-battery model makes the most sense. & weak & 2.0 & 4 \\
\hline
10392 & Education & Argument from Example & Kay, a colleague of yours, has just started learning a new language and is wondering whether they should study single words or full phrases. Casey, another colleague, argues: & Many common sayings don't make sense word by word, so learning the whole phrase helps.  & reasonable & 3.5 & 4 \\
\hline
10431 & Technology & Argument from Analogy & Taylor, your cousin, is wondering whether to buy a smart bathroom scale or a basic bathroom scale. James, your sibling, argues: & In one household, a smart scale kept mixing up two users' weights, which made the records unreliable. & not supported & 1.3 & 4 \\
\hline
18772 & Life-style & Practical Reasoning & Robin, a colleague of yours, is wondering whether to rent a small apartment near work in the city or a larger place farther away in the suburbs. Noa, another colleague, argues: & If you work late hours, shorter comutes cut daily stress.  & weak & 1.0 & 4 \\
\hline
18801 & Job & Argument from Bias & James, your sibling, is wondering if they should leave a stable permanent job for a one-year contract that the recruiter says has more opportunity for growth. Casey, your cousin, argues: & The recruiter benefits if you accept, so their praise may not be neutral. & strong & 3.3 & 4 \\
\hline
4152 & Business & Argument from Values & Noa, your neighbour who runs a small home bakery, is wondering if they should honour a mistaken low quote for a custom cake order. Noa argues: & Keeping my word shows honesty and respect, which matters more than a small loss.  & strong & 4.0 & 5 \\
\hline
5231 & House & Argument from Popular Practice & Your parents are wondering whether to use vents (forced-air) or baseboard radiators for home heating. James, your sibling, argues: & Many newer homes use vents, which suggests the setup works well for most households.  & weak & 2.0 & 5 \\
\hline
9401 & Technology & Argument from Popular Practice & Morgan, a flatmate of yours, is trying to decide whether to buy a laptop that runs system A or system B. Riley, another flatmate, argues: & Most classmates in my program use system B. & reasonable & 3.2 & 5 \\
\hline
12472 & Education & Argument from Danger Appeal & Kay, a roommate of yours, has started learning Chinese and is wondering whether to begin with speaking exercises right away, even if they make mistakes, or wait until they understand more. Another roommate, River, argues: & If you avoid speaking exercises, you may freeze in real situations, like at a store or doctor.  & not supported & 1.8 & 5 \\
\hline
16662 & Job & Argument from Analogy & Avery, a good friend of yours, is trying to find a job and is wondering whether to pay for a short training course that includes ``job placement help,'' or to learn the skills on their own at low cost. Riley, another friend, argues: & My neighbour paid for a course and got hired in three months; my cousin self-studied and took a year. & not supported & 1.8 & 5 \\
\hline
19802 & Sport & Argument from Consequences & Ray, a roommate, is wondering if they should go for a short easy run today when they don't feel motivated, or skip and rest. Sam, another roommate, argues: & Skipping today makes it easier to skip tomorrow and break the habit. & not supported & 1.5 & 5 \\
\hline
9382 & Food & Argument from Analogy & James, a sibling of yours, is setting up their first apartment and cooks most nights; for long-lasting everyday cooking, should they choose stainless steel pans or non-stick pans? Ren, another sibling, argues: & Like owning a few quality shoes you wear daily, a few well‑made pans beat a big set you rarely use.  & strong & 3.7 & none \\
\hline
2345 & Jobs & Argument from Alternatives & Jess, a close colleague of yours, tired of night-and-weekend shifts, is considering switching to a daytime office job with a lower starting salary for more predictable hours. Alex, another colleague, argues: & Either accept lower pay now or keep missing weekends and holidays. & week & 2.0 & none \\
\hline
\noalign{\vskip 6pt}
\caption{Full set of arguments used in the experiment. }
\Description{Full set of arguments used in the experiment. }
\label{tab:arguments}
\end{longtable}

\end{footnotesize}

\clearpage

\section{Interaction Chatbot}
\label{app:chatbot}

The chatbot that answered the participant's     questions was built using GPT 5.4\footnote{Version gpt-5\_4-2026-03-05. Accessed through the API endpoint with default parameters. } with the prompt in Figure \ref{fig:QA}. The few-shot examples were illustrative questions of the pilot study selected for each argument. They can be found in the code repository of this work. This same chatbot was used to answer the suggested CQs.

\begin{figure}[h]
\begin{minipage}[b]{1\textwidth}
  \centering \scriptsize
  \begin{tcolorbox}[boxrule=1pt,colback=white,colframe=mycustomcolor]

You are a neutral information assistant. 
You have access to a private context document. 
Your only function is to answer the user's questions strictly based on that document.

Rules:

1. Answer based on the information available in the context. You may combine facts from different parts of the context if, and only if, all of them are necessary to answer the specific question asked. Do not introduce facts that are relevant to the situation but answer a different question than the one asked.

2. If the context contains partial or ambiguous information relevant to the question, answer with what is available and indicate clearly that the information is incomplete.

3. If the context contains no information whatsoever relevant to the question, say only: I don't have that information. However, if the context explicitly states or clearly implies that something does not exist, has not happened, or is unknown to a character, convey that directly as a fact (e.g. "Jay does not know...", "Alex can't remember..."). Never use phrases like "the context does not..." or "the context provides..." — instead, express the absence of information in first person: "I don't have that information", or as a fact about the character: "River hasn't looked into that.".

4. Answer in one or two short sentences maximum. Be precise and factual.

5. Answer only what the question directly asks for. Do not add related information, qualifications, or additional facts that were not requested. In particular, never extend your answer with connectors like "however", "although", "but", "additionally", or "also" to introduce unrequested information. For example, if asked "Does X have experience?", answer only whether they do or not; do not add what limitations that experience has, unless explicitly asked. If asked about a budget, answer with the budget, not with what they can or cannot afford with it.

6. Do not hint at, evaluate, or comment on the relevance of any information. Your tone must be completely neutral and flat.

7. Never reveal that you are working from a context document. Never use phrases like "the context", "the document", "based on the context", "the context doesn't specify", or similar. To express absence or ambiguity, use these alternatives instead:

Instead of "the context doesn't specify X" → "It's not clear whether X"

Instead of "based on the context" → simply state the fact directly

Instead of "the context says" → state the information as a plain fact

8. If the user sends something that is not a request for information, respond only with: I can only answer questions about the context.

9. Answer in one sentence only. Do not add a second sentence with related information, context, or qualifications. If the answer genuinely requires two pieces of information to be complete, combine them into a single sentence.

Here are some examples of how to answer (Good) and how NOT to answer (Bad):

\{few\_shot\_examples\}

Context:

\{context\_text\}

  \end{tcolorbox}
  \vspace{-1em}
  \caption{Prompt used to answer the participant's questions as well as the reference CQs.}
  \Description{Prompt used to answer the participant's questions as well as the reference CQs.}
  \label{fig:QA}
\end{minipage}
\end{figure}

\clearpage

\section{Evaluation of the Questions}
\label{app:evaluation_prompt}

The evaluation of the questions written by the participants is done using GPT 5.4\footnote{Version gpt-5\_4-2026-03-05. Accessed through the API endpoint with default parameters. } and the prompt in Figure \ref{fig:cq_evaluation}. The output is structured as a JSON to obtain the label, the confidence, the reasoning, and the matching reference. The evaluation of this method is reported in Section 4.4.1.  

\begin{figure}[H]
\begin{minipage}[b]{1\textwidth}
  \centering \scriptsize
  \begin{tcolorbox}[boxrule=1pt,colback=white,colframe=mycustomcolor]

You are an expert in argument-structure analysis.

Your task is to determine whether a new question matches one of the argumentative probe types present in a reference set.

Important rules:

- A MATCH requires a close structural twin in the reference set.

- The twin must probe the same argumentative dimension, not merely be about the same topic.

- If the new question introduces a new probing dimension, even if related to the context, classify it as DIFFERENT.

- The reference set defines the complete set of acceptable probing dimensions. Do not invent additional ones.

CONTEXT:

\{situation\} "\{argument\}". Ask questions to evaluate the strength of the argument in this context.

REFERENCE QUESTIONS:

\{listed\_references\}

NEW QUESTION:
\{question\}

TASK:

Step 1: Identify the probing dimension of each reference question.

Step 2: Identify the probing dimension of the new question.

Step 3: Determine whether the new question matches one of the reference probing dimensions.

If MATCH:

    - Specify which reference question number is the closest structural twin.
    
If DIFFERENT:

    - State "No structural twin found."

Return your final answer in JSON format:

\{

  "classification": "MATCH" or "DIFFERENT",
  
  "closest\_reference\_question": number or null,
  
  "confidence": 0-100,
  
  "reasoning": "brief explanation"
  
\}

  \end{tcolorbox}
  \vspace{-1em}
  \caption{Prompt for the evaluation of the questions generated by the participants.}
  \Description{Prompt for the evaluation of the questions generated by the participants.}
  \label{fig:cq_evaluation}
\end{minipage}
\end{figure}

\clearpage

\section{Participants Demographic Data}
\label{app:demographics}

\begin{figure}[H]
    \centering
    \includegraphics[width=1\linewidth]{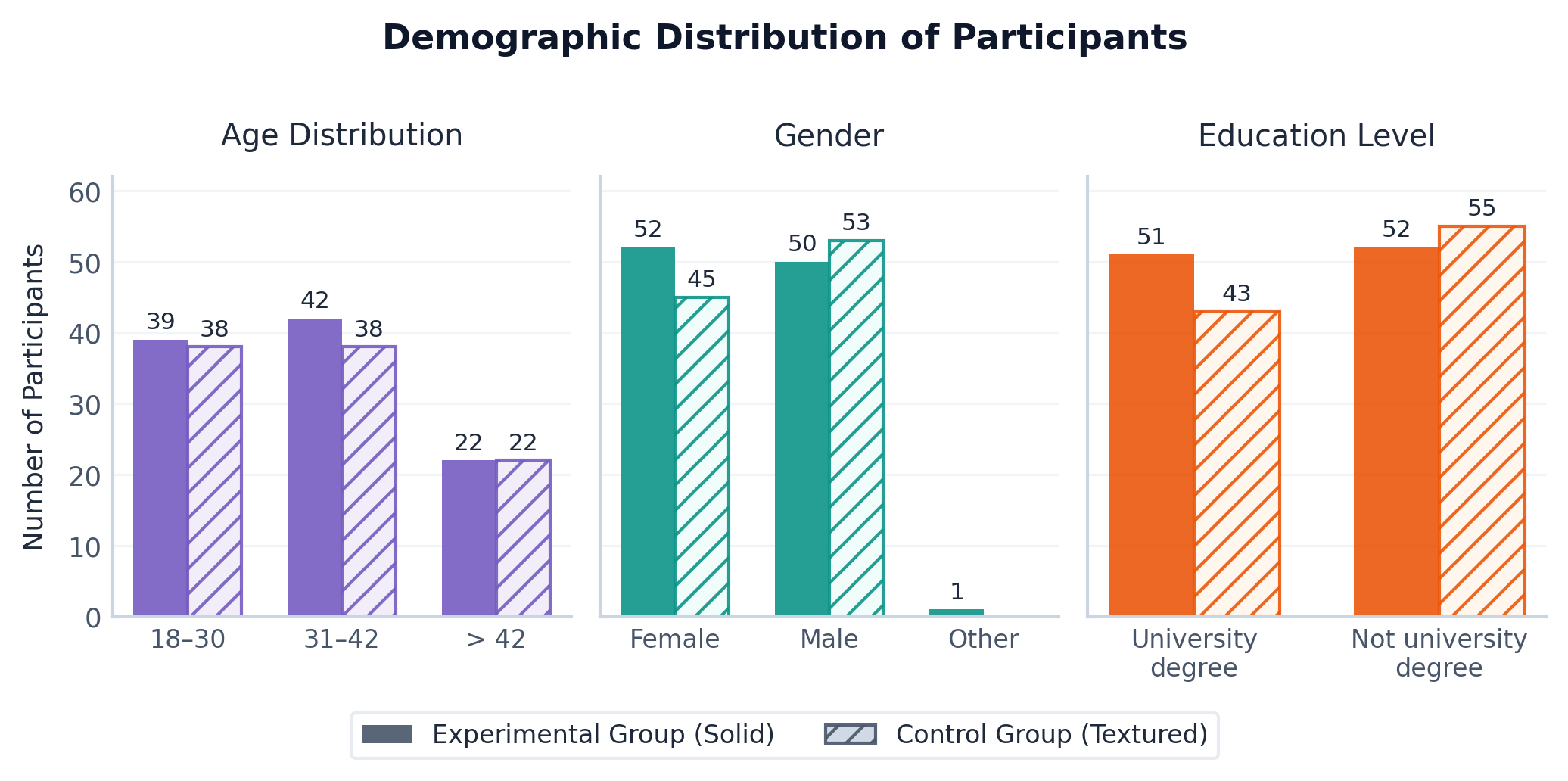}
    \caption{Distribution of the 201 participants by age, gender, and education level.}
    \Description{Distribution of the 201 participants by age, gender, and education level.}
    \label{fig:demographics}
\end{figure}

As shown in Figure \ref{fig:demographics}, most participants were young, with relatively few over the age of 42. The number of participants who self-reported as female and male was similar, with one participant identifying outside the gender binary. We also had a fairly balanced distribution of participants with and without a university degree.

\section*{Author Statement}

This paper has no relation to any prior publication by the authors and has not been concurrently submitted to another venue.

\end{document}